\documentclass[aps,preprint,superscriptaddress,singlecolumn,showkeys,longbibliography,nobibnotes,nofootinbib]{revtex4-2}
\usepackage[T1]{fontenc}
\usepackage[utf8]{inputenc}
\usepackage{lmodern}
\usepackage{times}
\usepackage{amsmath,amssymb,mathtools}
\usepackage{graphicx}
\usepackage{booktabs,multirow,threeparttable}
\usepackage{tabularray}
\UseTblrLibrary{booktabs}
\usepackage{enumitem}
\usepackage{adjustbox}
\usepackage[hidelinks,hypertexnames=false]{hyperref}
\usepackage{orcidlink}
\makeatletter
\AtBeginDocument{%
  \let\auto@bib\@empty
  \let\write@bibliographystyle\relax
  \renewcommand{\bibliography}[1]{}%
}
\makeatother
\providecommand{\symbfit}[1]{\boldsymbol{#1}}

\graphicspath{{images/}}
\begin{document}

\title{Feasibility-Aware Hybrid Quantum Optimization for Engineering Coverage Problems: A Unified Set Covering and Dominating Set Framework}
\author{Matheus Felix de Andrade\,\orcidlink{0009-0007-6440-5815}}
\email{matheus.felix.andrade@gmail.com}
\affiliation{Faculty of Chemical Engineering, University of Campinas, Campinas, SP 13083-859, Brazil}
\author{Arthur Kenzo Feltrin Iwakami\,\orcidlink{0000-0001-8888-2367}}
\affiliation{Gleb Wataghin Institute of Physics, University of Campinas, Campinas, SP 13083-859, Brazil}
\author{Fabrício Souza Luiz\,\orcidlink{0000-0002-6375-0939}}
\affiliation{Gleb Wataghin Institute of Physics, University of Campinas, Campinas, SP 13083-859, Brazil}
\author{Marcos Cesar de Oliveira\,\orcidlink{0000-0003-2251-2632}}
\affiliation{Gleb Wataghin Institute of Physics, University of Campinas, Campinas, SP 13083-859, Brazil}
\author{Sávio Souza Venâncio Vianna\,\orcidlink{0000-0003-0798-931X}}
\affiliation{Faculty of Chemical Engineering, University of Campinas, Campinas, SP 13083-859, Brazil}

\begin{abstract}
Coverage planning requires selecting the smallest set of resources
that covers every required location or scenario. We present a hybrid
quantum--classical framework for minimum set cover and minimum
dominating set problems. In both cases, a binary coverage matrix
defines a quadratic surrogate Hamiltonian for the Quantum Approximate
Optimization Algorithm (QAOA). After variational optimization, the
classical stage examines candidates in descending order of their exact
statevector probabilities, checks each candidate against the original
coverage constraints, and retains a feasible solution of minimum
cardinality among those examined. We evaluated the framework on seven instances with 4--24 binary
variables using ideal statevector simulations and instance-specific
configurations. In all seven cases, the selected solution achieved
full coverage and matched the minimum cardinality certified by the
classical Optimi solver, without greedy repair. The two smallest
instances were checked exhaustively. For the 24-variable instance,
the first optimal seven-element cover ranked 1,396th among
\(2^{24}\) candidates, and the 500,000 candidates examined included
64 distinct optimal covers. The same matrix formulation could support
sensor-placement studies in which each entry specifies whether a
candidate detector can detect a given release scenario.
\end{abstract}
\keywords{set covering | minimum dominating set
| quantum approximate optimization algorithm |
hybrid quantum--classical optimization | coverage planning}
\maketitle

\section{Introduction}\label{sec:introduction}

Combinatorial optimization problems arise in numerous fields of science and engineering. These problems involve selecting subsets of elements that satisfy a set of constraints while minimizing or maximizing an objective function. Applications can be found in logistics, network planning, industrial systems development, data science, service organization, and infrastructure analysis \cite{ref1,ref2}. A fundamental characteristic of these problems is the exponential growth of the solution space as the instance size increases, making their exact solution a significant computational challenge \cite{ref3}.

One of the canonical problems in combinatorial optimization is the Set Covering Problem (SCP). The objective of the SCP is to select the smallest possible number of subsets from a given collection such that every element of a universal set is covered. The SCP is classified as an NP-hard problem \cite{ref2,ref4,ref5,ref6}.

A problem directly related to the SCP is the Dominating Set Problem (DSP), which is formulated within graph theory. Given a graph \(G=(V,E)\), the objective is to identify a minimum subset of vertices such that every vertex in the graph either belongs to the dominating set or is adjacent to at least one vertex in that set. Like the SCP, the DSP belongs to the class of NP-hard problems and plays an important role in the modeling of networks and discrete systems \cite{ref7,ref8}. Owing to its mathematical structure, the DSP can be understood as a particular instance of a graph covering problem, thereby establishing a direct relationship between these two classical combinatorial optimization problems.

The computational complexity associated with these problems is closely related to the combinatorial nature of their solution spaces, which renders exact methods rapidly intractable as the number of variables increases \cite{ref3}. Over the past decades, several approaches have been developed to address these challenges, including binary integer programming, branch-and-bound algorithms, implicit enumeration methods, and heuristic and metaheuristic strategies designed to explore the solution space efficiently \cite{ref9,ref10}. Within classical computing, seminal integer-programming methods, such as the algorithm proposed by Balas \cite{ref11}, laid important foundations for solving binary optimization problems.

These approaches have been applied to process modeling
and design \cite{ref13}, sensor location and monitoring
\cite{ref12,ref14,ref15,ref16}, and logistics and resource
allocation \cite{ref17}.

Within this class of applications, sensor placement represents a relevant engineering perspective for coverage optimization. In gas-monitoring systems, each candidate sensor location may detect one or more release scenarios or monitored regions, allowing the layout-design problem to be represented through a binary coverage matrix. In a future CFD-coupled implementation, gas-concentration and dispersion fields generated for different release scenarios and operating conditions could be processed according to predefined detection criteria, such as concentration thresholds or maximum allowable detection times. The resulting binary detectability matrix would relate the scenarios or regions to be covered to the available candidate sensor locations. The optimization framework could subsequently be employed to identify a minimum subset of sensor positions satisfying the prescribed coverage requirements. However, the present study does not include CFD simulations, construct matrices from physical dispersion data, or evaluate a sensor-placement case. This connection is therefore introduced as a prospective engineering application rather than as a capability demonstrated by the current experiments.

Combinatorial optimization problems, including the Set Covering Problem and the Dominating Set Problem, can be reformulated as Quadratic Unconstrained Binary Optimization (QUBO) problems or, equivalently, mapped onto Ising Hamiltonians. This property makes such problems suitable for quantum optimization algorithms \cite{ref18}.

In this context, new computational approaches have been investigated to address large-scale combinatorial optimization problems. Among them, quantum computing has emerged as a promising paradigm capable of exploiting principles of quantum mechanics to process information in ways that differ fundamentally from classical computation \cite{ref19,ref20}.

In recent years, variational quantum algorithms have been investigated as potential tools for solving combinatorial optimization problems. These algorithms are particularly suited to Noisy Intermediate-Scale Quantum (NISQ) devices, in which the number of available qubits remains limited and quantum circuits are affected by substantial noise levels \cite{ref20}. Among these algorithms, the Quantum Approximate Optimization Algorithm (QAOA), proposed by Farhi et al.\ \cite{ref21}, has emerged as a promising strategy that combines parametrized quantum circuits with classical optimization techniques to explore the solution spaces of discrete optimization problems.

For constrained optimization, established approaches include
penalty formulations \cite{ref18}, problem-dependent mixing
operators, and classical post-processing of quantum-generated
candidates. The SCOOP framework, for example, combines QAOA
formulations with classical post-processing for constrained
problems, including minimum domination and set cover
\cite{ref24}. Alternating-operator constructions have also
been developed to explore feasible dominating sets
\cite{ref25}. These approaches highlight the importance of
distinguishing the variational objective from the feasibility
conditions and objective function of the original optimization
problem. For engineering coverage models, the final assessment
must therefore establish both whether all required elements
are covered and how many resources are selected.

In this work, we implement and evaluate a hybrid QAOA workflow
in which a binary coverage matrix provides the common input
for Hamiltonian construction and candidate verification.
The circuit combines a quadratic coverage surrogate,
trainable product-state preparation, an affine
parameterization of the layer angles, and a composite
mixer comprising $R_X$ and $R_Y$ rotations. Following
variational optimization, a classical procedure examines
probability-ranked candidates, verifies the original
covering constraints, and retains the feasible candidate
with the smallest cardinality among those evaluated.
An additive greedy procedure provides feasibility repair
when no feasible candidate is identified. This organization
allows set-cover and graph-domination inputs to be processed
using the same implementation.

The workflow is evaluated through ideal statevector
simulations on seven instances containing 4--24 decision
variables. The analysis considers solution feasibility,
cardinality, surrogate energy, selected-candidate probability,
optimization histories, and computational effort.
For all seven instances, the retained solutions achieve
complete coverage and match the optimal cardinalities
certified by Optimi \cite{ref30}, without requiring
greedy repair.
The assessment concerns the complete workflow under the
reported configurations and exact-probability extraction
procedure. Its coverage-matrix interface also provides
a route to future engineering applications, including
sensor placement using physically derived detectability
matrices.

\section{Background}\label{sec:background}

The Set Covering Problem (SCP) and the Dominating Set Problem (DSP) are classical combinatorial optimization problems that can be characterized through a shared binary covering structure. Despite their distinct mathematical origins, the SCP being formulated in terms of set systems and the DSP in terms of graphs, both problems seek a minimum-cardinality selection, represented by binary decision variables, that satisfies a set of covering or domination constraints.

\subsection{Set Covering Problem (SCP)}\label{sec:scp}

The Set Covering Problem (SCP) is a classical combinatorial optimization problem that seeks to select the smallest number of subsets required to cover all elements of a universal set. Let \(U = \left\{ 1,2,\ldots,m \right\}\) be a universal set and \(\mathcal{S} = \left\{ S_{1},S_{2},\ldots,S_{n} \right\}\) a collection of subsets. The objective is to select a subcollection of \(\mathcal{S}\) such that every element of \(U\) belongs to at least one of the selected subsets \cite{ref9,ref10}.

A binary decision variable \(x_{j}\) is associated with each subset \(S_{j}\) and defined as:

\begin{equation}
x_{j} = \left\{ \begin{matrix}
1, & \text{if~subset~}S_{j}\text{~is~selected}, \\
0, & \text{otherwise}.
\end{matrix} \right.
\tag{1}
\end{equation}

The relationship between the elements of the universal set and the available subsets can be represented by a binary covering matrix \(A \in \{ 0,1\}^{m \times n}\), whose entries are defined as:

\begin{equation}
A_{ij} = \left\{ \begin{matrix}
1, & \text{if~element~}i\text{~is~covered~by~subset~}S_{j}, \\
0, & \text{otherwise}.
\end{matrix} \right.
\tag{2}
\end{equation}

Using this notation, the SCP can be formulated as:

\begin{equation}
\underset{\mathbf{x}}{\min}\sum_{j = 1}^{n}x_{j}
\tag{3}
\end{equation}

subject to:

\begin{align}
\sum_{j=1}^{n} A_{ij}x_j &\geq 1, \quad i=1,\ldots,m, \tag{4}\\
x_j &\in \{0,1\}, \quad j=1,\ldots,n. \notag
\end{align}

In this formulation, the objective function minimizes the number of selected subsets, while the constraints ensure that every element of the universal set is covered. This matrix representation provides the mathematical basis for the subsequent Ising formulation and the implementation of the proposed QAOA framework.

\subsection{Dominating Set Problem (DSP)}\label{sec:dsp}

The Dominating Set Problem (DSP) seeks to determine a minimum subset of vertices capable of dominating all vertices of a graph. Given an undirected graph \(G = (V,E)\), a subset \(D \subseteq V\) is called a dominating set if every vertex \(i \in V\) either belongs to \(D\) or is adjacent to at least one vertex in \(D\)~\cite{ref7,ref8}.

Equivalently, a binary decision variable \(x_{i}\) can be associated with each vertex to indicate whether vertex \(i\) belongs to the dominating set:

\begin{equation}
x_{i} = \left\{ \begin{matrix}
1, & \text{if~vertex~}i\text{~belongs~to~the~dominating~set}, \\
0, & \text{otherwise}.
\end{matrix} \right.
\tag{5}
\end{equation}

The DSP can then be formulated as minimizing the number of selected vertices:

\begin{equation}
\underset{\mathbf{x}}{\min}\sum_{i \in V}^{}x_{i}
\tag{6}
\end{equation}

subject to:

\begin{align}
x_i + \sum_{j\in N(i)} x_j &\geq 1, \quad \forall i\in V, \tag{7}\\
x_i &\in \{0,1\}, \quad \forall i\in V, \notag
\end{align}

where \(N(i)\) denotes the set of vertices adjacent to vertex \(i\).

This formulation highlights the direct relationship between graph domination and covering. Each selected vertex covers itself and its adjacent neighbors. Therefore, the DSP can be regarded as a particular instance of a covering problem in which the covering matrix is constructed from the graph adjacency matrix while incorporating vertex self-coverage.

\subsection{Unified Coverage-Based Representation}\label{sec:unified-coverage}

The relationship between the SCP and the DSP becomes evident when both problems are expressed through a binary covering matrix. Let \(A \in \{ 0,1\}^{m \times n}\) be a matrix in which each row represents an element, region, or vertex to be covered, and each column represents a candidate decision variable. An entry \(A_{ij} = 1\) indicates that selecting variable \(x_{j}\) covers or dominates element \(i\). Under this representation, both the SCP and the DSP can be written in the following compact form:

\begin{equation}
\underset{\mathbf{x}}{\min}\;\mathbf{1}^{\mathsf{T}}\mathbf{x}
\tag{8}
\end{equation}

subject to:

\begin{align}
A\mathbf{x} &\geq \mathbf{1}, \tag{9}\\
\mathbf{x} &\in \{0,1\}^{n}. \notag
\end{align}

where \(\mathbf{1}\) denotes an all-ones vector of the appropriate dimension and the inequality is interpreted component-wise.

For the SCP, matrix \(A\) directly represents the covering relationship between the elements of the universal set and the available subsets. For the DSP, \(A\) is constructed from the adjacency matrix of the graph by incorporating the self-coverage of each vertex. Thus, \(A_{ij} = 1\) when \(i = j\) or when vertices \(i\) and \(j\) are adjacent.

Figure 1 illustrates this structural equivalence. Although the SCP and the DSP have distinct interpretations, both share the same feasibility condition, expressed as \(A\mathbf{x} \geq \mathbf{1}\). This unified representation enables the cost function, the Hamiltonian formulation, and the subsequent stages of the QAOA framework to be developed consistently for both problems.

\begin{figure}[!htbp]
\centering
\includegraphics[width=\textwidth]{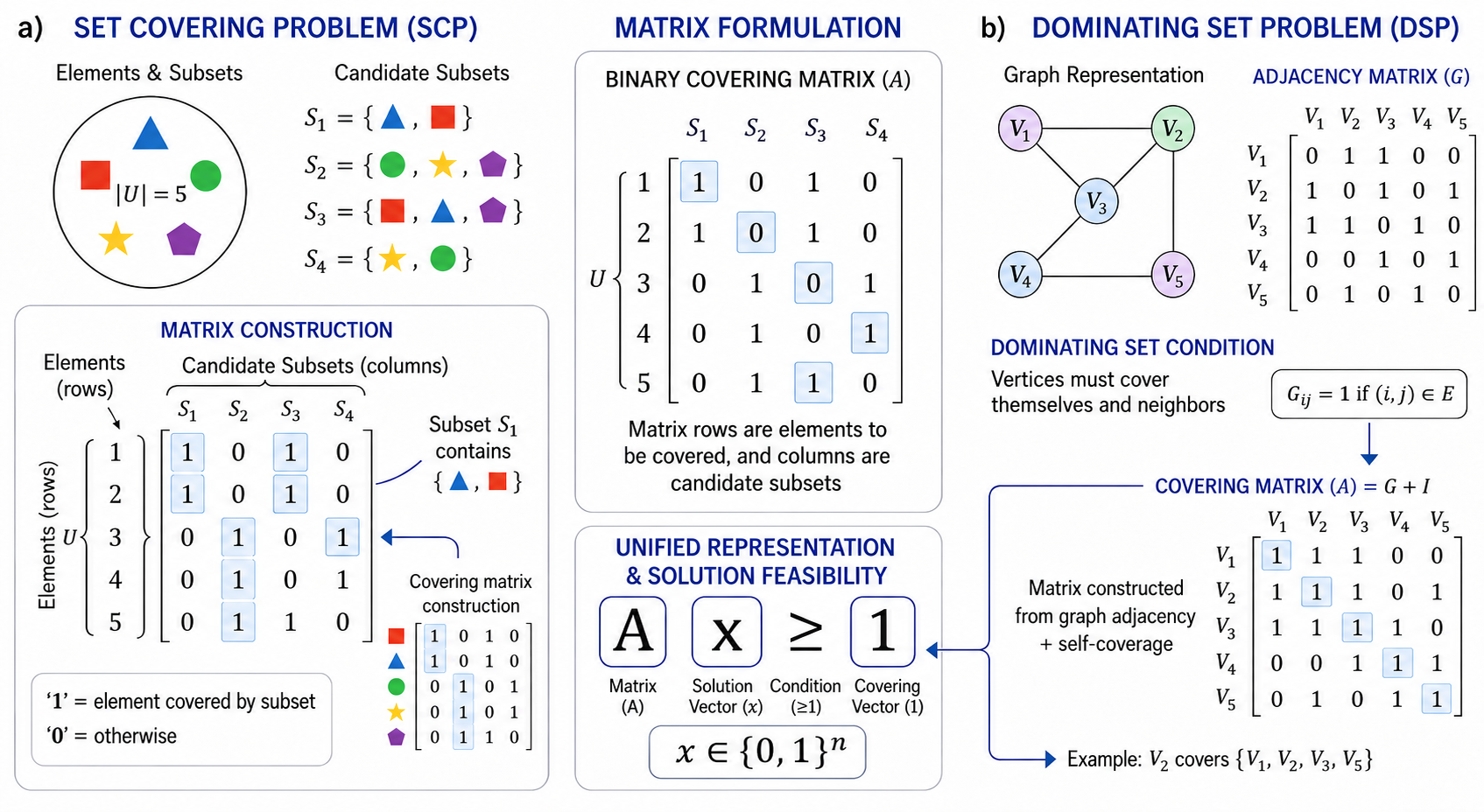}
\caption{Unified representation of the SCP and DSP through a binary covering matrix. For the SCP, the matrix rows represent the elements to be covered, whereas the columns represent the candidate subsets. For the DSP, the matrix is constructed from the graph adjacency matrix and incorporates vertex self-coverage. In both cases, solution feasibility is expressed by the condition $A\mathbf{x}\geq\mathbf{1}$.}\label{fig:unified-representation}
\end{figure}

\subsection{Coverage-Oriented QUBO and Ising Hamiltonian Formulation}\label{sec:qubo-ising}

To incorporate the unified covering representation into a variational quantum algorithm, the constrained binary problem must be mapped onto a cost function suitable for a Hamiltonian. In this study, a coverage-oriented quadratic formulation is employed, consisting of an objective term that favors compact solutions and a quadratic coverage surrogate that incorporates structural information from the covering matrix \(A\) into the energy landscape explored by QAOA.

Let \(\mathbf{x} \in \{ 0,1\}^{N}\) be a binary decision vector, where \(x_{j} = 1\) indicates that variable \(j\) is selected, whereas \(x_{j} = 0\) indicates that it is not selected. The objective term is defined as:

\begin{equation}
C_{obj}\left( \mathbf{x} \right) = \sum_{j = 1}^{N}x_{j}.
\tag{10}
\end{equation}

This term corresponds to the number of subsets, vertices, or subareas selected in the solution. Because both the SCP and the DSP seek solutions containing a minimum number of selected variables, minimizing \(C_{obj}\left( \mathbf{x} \right)\) favors the generation of sparser bitstrings.

Coverage information is incorporated through a quadratic term constructed from the binary matrix \(A\). For each element \(l\) to be covered, the variables contributing to its coverage are considered. The quadratic coverage surrogate employed in this study is
written as:

\begin{equation}
C_{cov}\left( \mathbf{x} \right) = \sum_{l = 1}^{M}\left( 1 - 2\sum_{j = 1}^{N}A_{lj}x_{j} + 2\sum_{j < k}^{}A_{lj}A_{lk}x_{j}x_{k} \right).
\tag{11}
\end{equation}
In this expression, $M$ denotes the number of elements,
regions, or vertices requiring coverage, whereas $N$
denotes the number of available decision variables.
Let $s_l=\sum_{j=1}^{N}A_{lj}x_j$ denote the coverage
multiplicity of row $l$. Because $A_{lj}$ and $x_j$
are binary, Eq.~(11) can be rewritten as
\[
C_{cov}(\mathbf{x})
=
\sum_{l=1}^{M}(s_l^2-3s_l+1)
=
-M+\sum_{l=1}^{M}(s_l-1)(s_l-2).
\]

The contribution of an individual row is minimized when
$s_l=1$ or $s_l=2$. It increases when the row is uncovered
($s_l=0$) or covered three or more times. Thus, the
surrogate favors coverage multiplicities of one or two,
whereas the original covering constraint accepts every
$s_l\geq 1$.

Consequently, this quadratic expression is not an exact
penalty representation of $A\mathbf{x}\geq\mathbf{1}$.
Increasing its weight does not establish a general
guarantee that minimizing the total cost recovers a
feasible minimum-cardinality cover. The expression is
used to shape the variational energy landscape.
Candidate feasibility and cardinality are evaluated
separately during classical post-processing using the
original covering constraints and objective.

The total cost function employed by the framework is expressed as:

\begin{equation}
C\left( \mathbf{x} \right) = \lambda_{cost}C_{obj}\left( \mathbf{x} \right) + \lambda_{cov}C_{cov}\left( \mathbf{x} \right),
\tag{12}
\end{equation}
where the first coefficient weights the term that minimizes the number of selected variables and the second coefficient weights the term associated with the covering structure. The following values define the baseline configuration:

\begin{equation}
\lambda_{cost} = 1, \quad
\lambda_{cov} = N + 1,
\tag{13}
\end{equation}
where N denotes the number of binary variables or, equivalently, the number of qubits in the instance. This baseline choice gives the coverage-dependent quadratic term greater weight than the cardinality term, biasing the search against uncovered elements while leaving final feasibility to explicit verification. The 24-variable execution used a coverage-term weight of 2.0, as detailed in Section 4.5.

Because \(C\left( \mathbf{x} \right)\) contains constant, linear, and quadratic terms in the binary variables, it can be written in the general QUBO form:

\begin{equation}
C\left( \mathbf{x} \right) = c_{0} + \sum_{j = 1}^{N}q_{j}x_{j} + \sum_{j < k}^{}q_{jk}x_{j}x_{k},
\tag{14}
\end{equation}
where \(c_{0}\) is a constant term, \(q_{j}\) are the linear coefficients, and \(q_{jk}\) are the quadratic coefficients determined from the covering matrix \(A\) and the weights \(\lambda_{cost}\) and \(\lambda_{cov}\).

To obtain the quantum representation, each binary variable \(x_{j}\) is mapped onto a qubit according to:

\begin{equation}
x_{j} = \frac{1 - Z_{j}}{2},
\tag{15}
\end{equation}
where \(Z_{j}\) denotes the Pauli-\(Z\) operator acting on qubit \(j\). Under this mapping, the objective term becomes:

\begin{equation}
H_{obj} = \lambda_{cost}\sum_{j = 1}^{N}\frac{1 - Z_{j}}{2}.
\tag{16}
\end{equation}

Applying the same mapping to the coverage term produces constant contributions, linear terms in \(Z_{j}\), and quadratic terms of the form \(Z_{j}Z_{k}\). The cost Hamiltonian can therefore be written as:

\begin{equation}
H_{C} = \alpha_{0}I + \sum_{j = 1}^{N}\alpha_{j}Z_{j} + \sum_{j < k}^{}\alpha_{jk}Z_{j}Z_{k},
\tag{17}
\end{equation}
where \(I\) is the identity operator, \(\alpha_{0}\) represents a constant energy shift, \(\alpha_{j}\) are the coefficients of the linear terms, and \(\alpha_{jk}\) are the coefficients associated with the quadratic interactions between qubits.

The coefficients \(\alpha_{0}\), \(\alpha_{j}\), and \(\alpha_{jk}\) are obtained automatically by expanding the surrogate cost function. The constant term is retained in the energy calculation, although it does not affect the location of the minimum of the cost function. The Hamiltonian \(H_{C}\) thus defines the energy landscape explored by the QAOA circuit.

The Hamiltonian is not employed as the sole mechanism for ensuring feasibility. Instead, it serves as an energy function that guides the variational procedure toward promising regions of the search space. After probability ranking, each candidate bitstring is converted into a binary vector and explicitly evaluated against the original covering condition \(A\mathbf{x} \geq \mathbf{1}\mathbf{.}\)

If no feasible candidate is found among the top-$k$
bitstrings, the greedy repair procedure described in
Section~\ref{sec:top-k-repair} is initialized from
the highest-probability bitstring. The method therefore combines a QAOA-compatible quadratic formulation with explicit feasibility verification and recovery, thereby preserving the original covering condition of both the SCP and the DSP.

\section{Hybrid QAOA Framework for Covering and Dominating Problems}\label{sec:hybrid-framework}

The formulation introduced in the previous section enables both the Set Covering Problem (SCP) and the Dominating Set Problem (DSP) to be represented through a common binary covering structure. From the binary matrix \(A\), a coverage-oriented quadratic cost function is constructed and subsequently mapped onto a Hamiltonian compatible with variational quantum algorithms.

However, for constrained problems such as the SCP and the DSP, minimizing the expected energy alone does not guarantee that the selected bitstrings satisfy the original feasibility condition \(Ax \geq 1\). A candidate solution may exhibit low energy while still leaving some elements uncovered or some vertices undominated. Therefore, the method must be assessed not only in terms of final energy but also with respect to feasibility and the number of variables selected in the resulting solution.

This study proposes a hybrid framework based on the Quantum Approximate Optimization Algorithm (QAOA), in which the quantum circuit acts as a generator of a probability distribution over candidate solutions, while complementary classical stages are used to select, validate, and, when necessary, repair the probability-ranked candidates. The proposed framework integrates five main components: a coverage-oriented Hamiltonian, probabilistic initialization, linear parametrization of the variational angles, a modified mixer, and top-k selection followed by greedy repair.

These components play complementary roles. The Hamiltonian guides the variational optimization, the QAOA circuit probabilistically explores the solution space, and the subsequent classical post-processing explicitly verifies feasibility. In this way, the framework preserves the original covering condition $A\mathbf{x}\geq\mathbf{1}$ while adapting the search process to the hybrid quantum--classical nature of algorithms intended for NISQ devices.

\subsection{Framework Overview}\label{sec:framework-overview}

The proposed framework organizes the solution procedure into three main components: energy formulation, variational evolution, and classical post-processing. Together, these components establish the connection between the matrix representation of the problem, the QAOA circuit, and the final stage of candidate-solution selection and validation.

The first component concerns the energy formulation of the problem. Matrix \(A\) is used to construct a quadratic cost function comprising an objective term associated with minimizing the number of selected variables and a second term that incorporates the covering structure. This cost function is subsequently mapped onto an Ising Hamiltonian compatible with variational quantum circuits.

The second component corresponds to the variational implementation of QAOA. The circuit is initialized using a probabilistic strategy in which each qubit is assigned an initial selection bias associated with its corresponding decision variable. The quantum state then evolves through alternating cost unitaries, generated by the cost Hamiltonian, and mixing unitaries, which redistribute probability amplitudes among computational-basis states. In this study, this stage incorporates two main modifications: a linear parametrization of the variational angles and a mixer composed of \(R_{X}\) and \(R_{Y}\) rotations.

The third component concerns the classical interpretation of the probability-ranked bitstrings. After the variational parameters have been optimized, the circuit generates a probability distribution over candidate solutions. Rather than assuming that the most probable bitstring necessarily corresponds to the best solution, the framework evaluates the top-\(k\) candidates with the highest probabilities. Each bitstring is explicitly assessed against the original feasibility condition, \(A\mathbf{x} \geq \mathbf{1}\mathbf{.}\)

If one or more feasible solutions are identified, the candidate containing the smallest number of selected variables is retained. If none of the top-\(k\) candidates is feasible, a greedy repair procedure based on marginal coverage gain---the number of currently uncovered elements newly covered by a candidate variable---is applied.

Figure 2 summarizes the overall architecture of the proposed hybrid framework. Probabilistic initialization, linear parametrization of the variational angles, and the modified mixer define the variational circuit, whereas the classical post-processing stage performs candidate selection, feasibility verification, and, when necessary, solution repair.

\begin{figure}[!htbp]
\centering
\includegraphics[width=\textwidth]{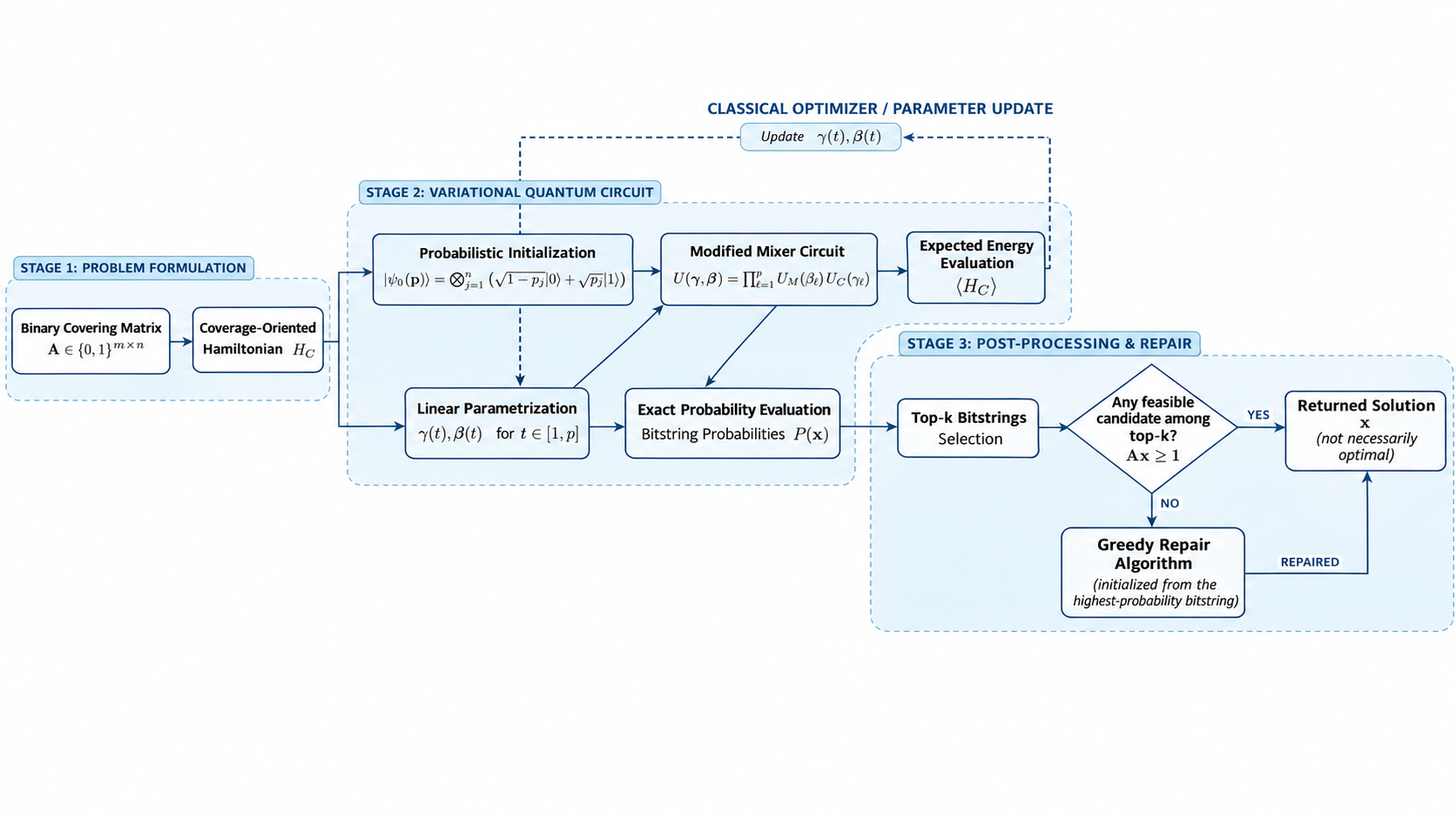}
\caption{  Overall architecture of the proposed hybrid QAOA framework. The binary covering matrix $A$ is used to construct the coverage-oriented Hamiltonian. Probabilistic initialization, linear parametrization of the variational angles, and the modified mixer constitute the variational circuit. The exact output probabilities are evaluated and ranked,
and the top-$k$ candidates are checked for feasibility.
If none is feasible, greedy repair is initialized from
the highest-probability bitstring.}\label{fig:framework-architecture}
\end{figure}

This organization highlights the hybrid nature of the proposed approach. The quantum component generates a structured probability distribution over the solution space, whereas the classical component evaluates, selects, and, when necessary, repairs the candidate solutions. The framework therefore combines probabilistic exploration with explicit feasibility verification while preserving the original covering condition shared by the SCP and the DSP.

\subsection{Coverage-Oriented Cost Hamiltonian}\label{sec:cost-hamiltonian}

A central component of the proposed framework is the coverage-oriented cost Hamiltonian. Rather than considering only the minimization of the number of selected variables, it incorporates the covering structure encoded in the binary matrix \(A\). Consequently, the energy landscape explored by QAOA reflects two complementary objectives: favoring compact solutions and promoting selection patterns consistent with the covering requirements of the instance.

This feature is particularly important for covering and domination problems because a bitstring containing only a small number of selected variables may still be infeasible if it leaves elements uncovered or vertices undominated. The coverage-oriented term therefore acts as an energetic bias that makes selection patterns poorly aligned with the instance structure less favorable. The complete derivation of the quadratic cost function and its mapping onto the corresponding Ising Hamiltonian is presented in Section 2.4.

Within the proposed framework, the Hamiltonian coefficients are automatically generated from the binary covering matrix. For the DSP, this corresponds to the graph-derived covering matrix, which incorporates both adjacency relationships and vertex self-coverage. After the binary-to-Ising transformation, the resulting cost Hamiltonian contains constant contributions, linear Pauli-\(Z\) terms, and pairwise \(Z_{j}Z_{k}\) interactions. These terms encode the objective and covering information required to guide the variational evolution of the QAOA circuit.

In the baseline configuration, the coverage contribution is assigned a greater weight than the objective term associated with the number of selected variables: the objective-term weight is 1 and the coverage-term weight is N + 1, where N is the number of binary decision variables. This weighting strategy is intended to reduce the energetic preference for excessively sparse bitstrings that achieve a low objective value while failing to provide complete coverage. The 24-variable execution used a coverage-term weight of 2.0, as detailed in Section 4.5.

Nevertheless, the coverage-oriented Hamiltonian is not used as an exact enforcement mechanism for the original constraints. Because QAOA generates a probability distribution over candidate bitstrings, low-energy solutions may still violate one or more covering requirements. The Hamiltonian therefore guides the search toward promising regions of the solution space, whereas feasibility is explicitly verified during classical post-processing using \(A\mathbf{x} \geq \mathbf{1}\mathbf{.}\)

If no feasible candidate is found among the top-$k$
bitstrings, the greedy repair procedure described in
Section~\ref{sec:top-k-repair} is initialized from
the highest-probability bitstring. At each iteration, the marginal coverage gain of an unselected variable is defined as the number of currently uncovered rows of the coverage matrix that would become covered if that variable were added to the candidate solution. The variable providing the largest marginal gain is selected, and this procedure is repeated until complete coverage is achieved or no variable with a positive gain remains. The repaired candidate is then evaluated again against the original covering condition. Thus, energetic guidance and explicit constraint verification play complementary roles within the proposed hybrid framework.

\subsection{Probabilistic Initialization Strategy}\label{sec:probabilistic-initialization}

In conventional QAOA, the initial state is typically prepared as a uniform superposition of all computational basis states \cite{ref21}. This choice enables broad exploration of the search space without introducing an explicit initial preference regarding the number or identity of the selected variables. However, covering and domination problems exhibit a characteristic solution structure: a limited number of variables should be selected while all covering requirements remain satisfied.

To introduce an initial preference for sparse selections,
the framework uses biased product-state preparation.
Related state-preparation strategies have been studied
in warm-start quantum optimization, where classical
relaxations provide initial variable values
\cite{ref22}. In the present implementation, the initial
selection probabilities are uniform across variables,
and the preparation angles remain trainable. These
probabilities are not derived from a classical relaxation
or a previously computed solution.

The strategy is defined by an initial probability vector:

\begin{equation}
\mathbf{c}^{*} = \left( c_{1}^{*},c_{2}^{*},\ldots,c_{N}^{*} \right),
\tag{18}
\end{equation}
where \(c_{j}^{*} \in \lbrack 0,1\rbrack\) represents the initial selection probability assigned to decision variable \(x_{j}\). To avoid probabilities exactly equal to 0 or 1, the implementation first clips each component according to:

\begin{equation}
{\widetilde{c}}_{j}^{*} = \min\left( 1 - \varepsilon,\max\left( \varepsilon,c_{j}^{*} \right) \right)
\tag{19}
\end{equation}
with \(\varepsilon = 0.01\). Each regularized probability is then converted into an initial rotation angle:

\begin{equation}
\theta_{j}^{(0)} = 2\arcsin\left( \sqrt{{\widetilde{c}}_{j}^{*}} \right).
\tag{20}
\end{equation}

Here, the superscript \(0\) denotes the initial value before optimization. Applying \(R_{Y}\left( \theta_{j}^{(0)} \right)\) to qubit \(j\), initially prepared in \(\mid 0\rangle\), produces:

\begin{equation}
R_{Y}\left( \theta_{j}^{(0)} \right) \mid 0\rangle = \sqrt{1 - {\widetilde{c}}_{j}^{*}} \mid 0\rangle + \sqrt{{\widetilde{c}}_{j}^{*}} \mid 1\rangle.
\tag{21}
\end{equation}

Accordingly, before variational optimization, the probability of measuring qubit \(j\) in state \(\mid 1\rangle\) is \({\widetilde{c}}_{j}^{*}\). Larger values increase the initial tendency to select the corresponding variable, whereas smaller values favor the \(\mid 0\rangle\) state.

In the proposed implementation, these preparation angles do not remain fixed after initialization. Instead, they are included in the complete variational parameter vector and updated by the classical optimizer together with the coefficients that determine the QAOA parameter trajectories. Therefore, \(\mathbf{c}^{*}\) specifies the starting point of the variational search but does not impose a permanent selection bias throughout optimization. The initial circuit state is:

\begin{equation}
\mid \psi_{0}(\symbfit{\theta}^{(0)})\rangle = \bigotimes_{j = 1}^{N}\left\lbrack \sqrt{1 - {\widetilde{c}}_{j}^{*}} \mid 0\rangle + \sqrt{{\widetilde{c}}_{j}^{*}} \mid 1\rangle \right\rbrack,
\tag{22}
\end{equation}
whereas the optimized preparation state depends on the final trainable angles \(\symbfit{\theta}\).

When prior information about promising variables is available, larger initial probabilities may be assigned to their corresponding components. In the experiments reported in this study, however, no variable-specific preference was introduced. The baseline configuration assigned the same initial probability to every variable:

\begin{equation}
c_{j}^{*} = 0.1,\forall j = 1,\ldots,N.
\tag{23}
\end{equation}

For the baseline configuration, this uniform sparse initialization yields an expected initial number of selected variables equal to:

\begin{equation}
\mathbb{E}_{\psi_{0}}\left\lbrack \sum_{j = 1}^{N}x_{j} \right\rbrack = \sum_{j = 1}^{N}c_{j}^{*} = 0.1N.
\tag{24}
\end{equation}

Thus, the initial bias concerns the density of the candidate solutions rather than the identity of particular variables. Because the preparation angles subsequently remain trainable, the optimizer may move away from this initial sparse distribution whenever doing so reduces the expected energy. Feasibility is not assumed to result from the initialization and is instead promoted by the coverage-oriented cost Hamiltonian and explicitly verified during classical post-processing.

\subsection{Linear Parameter Trajectory}\label{sec:linear-trajectory}

In the conventional QAOA formulation with depth \(p\), each layer contains one cost angle and one mixer angle: \(\gamma_{k}\), which controls the cost evolution, and \(\beta_{k}\), which controls the mixing evolution. The corresponding layer-dependent parameter set can be written as:

\begin{equation}
\left\{ \gamma_{0},\ldots,\gamma_{p - 1},\beta_{0},\ldots,\beta_{p - 1} \right\},
\tag{25}
\end{equation}
resulting in \(2p\) layer-dependent QAOA evolution parameters.

Structured parameterizations provide alternatives to
optimizing every layer angle independently.
Barren-plateau analyses identify gradient concentration
as a potential training difficulty for certain classes
of parameterized quantum circuits \cite{ref23}.
These results do not establish the training behavior
of the circuit considered here. Linear-ramp schedules
have also been used to specify QAOA layer angles
\cite{ref31}. In the present implementation, the slopes
and intercepts of the affine trajectories are themselves
variational parameters.

The implemented circuit generates the layer-dependent
cost and mixer angles from four global coefficients.
For layer $k=0,1,\ldots,p-1$, the angles are defined as
\begin{equation}
\gamma_k=a_{\gamma}\frac{k}{p}+b_{\gamma},
\tag{26}
\end{equation}
and
\begin{equation}
\beta_k=a_{\beta}\frac{k}{p}+b_{\beta}.
\tag{27}
\end{equation}
The coefficients $a_{\gamma}$ and $a_{\beta}$ determine
the slopes, whereas $b_{\gamma}$ and $b_{\beta}$ determine
the intercepts. The corresponding coefficient vector is
\begin{equation}
\symbfit{\phi}
=
\left(a_{\gamma},b_{\gamma},a_{\beta},b_{\beta}\right).
\tag{28}
\end{equation}

The $N$ state-preparation angles introduced in
Section~\ref{sec:probabilistic-initialization} are also
optimized. The complete parameter vector stored by
the implementation is therefore
\begin{equation}
\symbfit{\vartheta}
=
\left(\theta_1,\ldots,\theta_N,
a_{\gamma},b_{\gamma},a_{\beta},b_{\beta}\right).
\tag{29}
\end{equation}

For $p=1$, only layer $k=0$ is present, giving
\begin{equation}
\gamma_0=b_{\gamma},
\qquad
\beta_0=b_{\beta}.
\tag{30}
\end{equation}
The two slope coefficients do not affect the circuit
or its objective function. Thus, although the stored
parameter vector contains $N+4$ entries, only $N+2$
parameters affect the circuit at this depth.

For $p=2$, the four affine coefficients provide an
invertible reparameterization of the two cost angles
and two mixer angles. Any pair of angles can be
represented by an affine trajectory through two
layers. Consequently, the parameterization imposes
no restriction on the layer angles at this depth,
and the circuit has $N+4$ active variational parameters,
including state preparation.

For $p>2$, the affine trajectories restrict the
$2p$ layer angles to four independently optimized
coefficients. This reduces the layer-dependent
parameter count while retaining the $N$ trainable
preparation angles. The reported experiments use
only $p=1$ and $p=2$; therefore, parameter reduction
at larger depths and its effect on optimization
remain to be investigated.

\subsection{Modified Mixer Operator}\label{sec:modified-mixer}

The mixing operator plays a central role in QAOA by redistributing amplitudes among computational basis states and enabling the variational circuit to explore different regions of the solution space. In the conventional formulation, the mixer is commonly constructed from rotations around the \(X\)-axis \cite{ref21}:

\begin{equation}
U_{M}^{(X)}\left( \beta_{k} \right) = \prod_{j = 1}^{N}R_{X}^{(j)}\left( 2\beta_{k} \right).
\tag{31}
\end{equation}

This operator induces transitions between the computational basis states by changing the occupation probabilities of the binary variables.

In the proposed framework, the conventional \(R_{X}\) mixer is extended through the sequential application of \(R_{X}\) and \(R_{Y}\) rotations to each qubit. For layer \(k\), the mixing operation applied to qubit \(j\) is defined as:

\begin{equation}
U_{M,j}\left( \beta_{k} \right) = R_{Y}^{(j)}\left( 2\beta_{k} \right)R_{X}^{(j)}\left( 2\beta_{k} \right).
\tag{32}
\end{equation}

According to the conventional right-to-left operator ordering, \(R_{X}^{(j)}\left( 2\beta_{k} \right)\) acts first, followed by \(R_{Y}^{(j)}\left( 2\beta_{k} \right)\). The complete mixing operator is therefore:

\begin{equation}
U_{M}\left( \beta_{k} \right) = \prod_{j = 1}^{N}R_{Y}^{(j)}\left( 2\beta_{k} \right)R_{X}^{(j)}\left( 2\beta_{k} \right).
\tag{33}
\end{equation}

Because operations acting on different qubits commute, the product ordering over \(j\) does not affect the resulting state. However, the order of the \(R_{X}\) and \(R_{Y}\) rotations applied to the same qubit is relevant because these rotations generally do not commute.

The two rotations share the same layer parameter \(\beta_{k}\). Consequently, the modified mixer does not introduce additional independently optimized parameters relative to the conventional single-parameter mixer. Nevertheless, it produces a richer single-qubit transformation by combining rotations around two noncommuting axes of the Bloch sphere. The \(R_{X}\) component provides the conventional mixing action, whereas the subsequent \(R_{Y}\) rotation introduces a complementary transformation of the amplitudes and phases. This construction is intended to increase the flexibility of the variational evolution without expanding the dimensionality of the classical parameter space.

The modified mixer does, however, require an additional single-qubit rotation per qubit and per QAOA layer compared with the conventional \(R_{X}\) only mixer. Its circuit contribution therefore scales linearly with both the number of qubits and the circuit depth. Since all single-qubit rotations within the same stage can be applied in parallel, the additional gate count does not necessarily translate into a proportional increase in logical circuit depth, although its practical cost depends on the target hardware, gate decomposition, and transpilation procedure.

Importantly, this mixer is not designed as a constraint-preserving operator. It explores the full computational Hilbert space and may transfer amplitude between feasible and infeasible bitstrings. This choice avoids the need to construct instance-specific mixers for different covering matrices or constraint structures, thereby preserving the unified treatment of the SCP and the DSP. The covering information is instead encoded in the cost Hamiltonian, while candidate feasibility is explicitly verified during classical post-processing using the condition \(A\mathbf{x} \geq \mathbf{1}\mathbf{.}\) Accordingly, the components of the proposed hybrid framework perform complementary functions: the cost Hamiltonian provides energetic guidance based on solution cost and coverage structure; the modified mixer promotes exploration through sequential rotations around the \(X\)- and \(Y\)-axes; and the classical post-processing stage identifies feasible candidates and attempts to repair infeasible ones when necessary. This separation avoids relying on the mixer as an exact feasibility mechanism while maintaining a common circuit construction for both covering and domination problems.

\subsection{Top-\texorpdfstring{$k$}{k} Probability-Based Selection and Greedy Feasibility Repair}\label{sec:top-k-repair}

The output of the variational quantum circuit is a probability distribution over computational-basis bitstrings rather than a single deterministic solution \cite{ref21}. Each bitstring represents a possible assignment of the binary decision variables of the original combinatorial problem. For covering and domination problems, however, the bitstring with the highest probability does not necessarily correspond to the most suitable solution. A highly probable candidate may contain relatively few selected variables while leaving some elements uncovered or some vertices undominated.

For this reason, the proposed framework evaluates the \(k\) bitstrings with the highest probabilities instead of considering only the most probable outcome. This strategy makes broader use of the information contained in the probability distribution generated by the circuit. A high-quality feasible solution may not occupy the first position in the probability ranking but may still appear among the most representative candidates.

Let \(P\left( \mathbf{b} \right)\) denote the probability assigned by the optimized quantum circuit to bitstring \(\mathbf{b}\), and let \(\mathcal{B}_{k}\) denote the set of the \(k\) highest-probability bitstrings:

\begin{equation}
\mathcal{B}_{k} = \operatorname{TopK}_{\mathbf{b} \in \{ 0,1\}^{N}}P\left( \mathbf{b} \right).
\tag{34}
\end{equation}

For each candidate \(\mathbf{b} \in \mathcal{B}_{k}\), the associated set of selected variables is defined as:

\begin{equation}
S\left( \mathbf{b} \right) = \left\{ j \in \{ 1,\ldots,N\} \mid b_{j} = 1 \right\}.
\tag{35}
\end{equation}

The bitstring is then mapped to the binary decision vector:

\begin{equation}
\mathbf{x}(\mathbf{b}) = (b_{1},b_{2},\ldots,b_{N})^{\mathsf{T}},
\tag{36}
\end{equation}
and its feasibility is explicitly evaluated using the original covering condition: \(A\mathbf{x}\left( \mathbf{b} \right) \geq \mathbf{1}\mathbf{.}\)

This verification is required because neither the probability assigned to a bitstring nor its corresponding energy alone guarantees satisfaction of all covering constraints.

Let:

\begin{equation}
\mathcal{F}_{k} = \left\{ \mathbf{b} \in \mathcal{B}_{k} \mid A\mathbf{x}(\mathbf{b}) \geq \mathbf{1} \right\}
\tag{37}
\end{equation}

denote the subset of feasible candidates identified among the top-\(k\) bitstrings. If \(\mathcal{F}_{k} \neq \varnothing\), the framework selects the feasible candidate containing the smallest number of active variables:

\begin{equation}
\mathbf{b}^{*} \in \arg{\underset{\mathbf{b} \in \mathcal{F}_{k}}{\min}{\parallel \mathbf{x}(\mathbf{b}) \parallel}_{1}}.
\tag{38}
\end{equation}

Since the decision variables are binary,

\begin{equation}
{\parallel \mathbf{x}(\mathbf{b}) \parallel}_{1} = \sum_{j = 1}^{N}b_{j} = \mid S\left( \mathbf{b} \right) \mid ,
\tag{39}
\end{equation}
which corresponds directly to the objective value of the unweighted SCP or DSP formulation. When two or more feasible candidates have the same cardinality, the candidate with the highest circuit probability \(P\left( \mathbf{b} \right)\) is selected. Therefore, feasibility and the original combinatorial objective take precedence over probability in the final selection.

If no feasible candidate is found among the top-\(k\) bitstrings and total coverage enforcement is enabled, the framework activates an additive greedy feasibility-repair procedure. According to the implemented algorithm, the repair is initialized from the highest-probability bitstring in the complete output distribution:

\begin{equation}
\mathbf{b}^{(0)} \in \arg{\underset{\mathbf{b} \in \{ 0,1\}^{N}}{\max}P\left( \mathbf{b} \right)},
\tag{40}
\end{equation}
with the corresponding initial selected set given by

\begin{equation}
S^{(0)} = S\left( \mathbf{b}^{(0)} \right).
\tag{41}
\end{equation}

Thus, the candidate used to initialize the repair is not necessarily the candidate with the lowest cardinality or the fewest uncovered elements (i.e., the smallest coverage deficit). It is specifically the most probable bitstring generated by the optimized quantum circuit.

For a selected set \(S^{(t)}\) at repair iteration \(t\), the set of currently uncovered elements is defined as:

\begin{equation}
U_{uncov}\left( S^{(t)} \right) = \left\{ i \in \{ 1,\ldots,M\}\text{\:\,}|\text{\:\,}\sum_{j \in S^{(t)}}^{}A_{ij} = 0 \right\}.
\tag{42}
\end{equation}

For each unselected variable \(j \notin S^{(t)}\), its marginal coverage gain is calculated as:

\begin{equation}
g\left( j\mid S^{(t)} \right) = \mid \left\{ i \in U_{uncov}\left( S^{(t)} \right) \mid A_{ij} = 1 \right\} \mid .
\tag{43}
\end{equation}

At each iteration, the algorithm selects an unselected variable that maximizes this marginal gain. When multiple variables provide the same maximum gain, the implementation selects the variable with the smallest index. The selection rule can therefore be written as:

\begin{equation}
j_{t}^{*} = \min\left\lbrack \arg\underset{j \notin S^{(t)}}{\max}g\left( j\mid S^{(t)} \right) \right\rbrack.
\tag{44}
\end{equation}

The selected set is then updated according to:

\begin{equation}
S^{\left( t+1 \right)} = S^{(t)} \cup \left\{ j_{t}^{*} \right\}.
\tag{45}
\end{equation}

After each addition, the set of uncovered elements is recalculated. The procedure continues until:

\begin{equation}
U_{uncov}\left( S^{(t)} \right) = \varnothing,
\tag{46}
\end{equation}
which is equivalent to satisfying: \(A\mathbf{x} \geq \mathbf{1}\mathbf{.}\)

The repair can reach total coverage only if every required element is covered by at least one available variable. If:

\begin{equation}
\underset{j \notin S^{(t)}}{\max}g\left( j\mid S^{(t)} \right) = 0
\tag{47}
\end{equation}
While:

\begin{equation}
U_{uncov}\left( S^{(t)} \right) \neq \varnothing,
\tag{48}
\end{equation}
no additional variable can cover the remaining elements, and the repair cannot produce a feasible solution. The benchmark matrices considered in this study are assumed to represent coverable instances.

The greedy procedure should be interpreted as a feasibility-recovery mechanism rather than as an independent optimization method or a replacement for the variational quantum search. Its initial solution is obtained from the probability distribution generated by the quantum circuit, and the repair preserves every variable already selected in that candidate while adding variables required to satisfy the remaining constraints. Because the procedure does not include a subsequent variable-removal stage, the repaired solution is feasible but is not necessarily minimal or globally optimal.

Accordingly, the final solution can be classified into two categories. A direct top-\(k\) solution is obtained when at least one feasible candidate is found among the \(k\) highest-probability bitstrings. A greedy-repaired solution is obtained when none of the top-\(k\) candidates is feasible and the highest-probability bitstring must be complemented through variable addition.

By combining top-\(k\) probability-based selection, explicit feasibility verification, and greedy repair, the proposed framework reduces its dependence on a single circuit outcome and makes broader use of the probability distribution produced by the optimized quantum circuit. This approach is particularly relevant to constrained combinatorial problems, for which solution quality must be assessed using both objective value and feasibility rather than inferred exclusively from energy or probability.

\section{Computational Methodology and Experimental Setup}\label{sec:methodology}

This section describes the computational methodology employed to evaluate the proposed hybrid QAOA framework. The experiments were conducted using problem instances represented by binary matrices \(A\), which encode the covering or domination relationships and constitute the common input for the automatic construction of the cost Hamiltonian, the implementation of the QAOA circuit, and the final verification of solution feasibility.

The experimental workflow follows the stages introduced in Section 3: loading and validating the input instance; automatically constructing the coverage-oriented cost Hamiltonian; configuring the variational circuit with trainable probabilistic initialization, linear parameter trajectories, and the composite \(R_{X}\)-\(R_{Y}\) mixer; performing classical optimization; evaluating the probability distribution over computational-basis bitstrings; selecting the top-\(k\) highest-probability candidates; explicitly verifying their feasibility; and, when necessary, applying the additive greedy feasibility-repair procedure.

For each instance, the number of qubits was set equal to the number N of binary decision variables. The baseline initial probability vector assigned a uniform value of 0.10 to every variable. The 24-variable execution used a uniform value of 0.28, as summarized at the end of Section 4.5. These values established the starting points of the trainable RY preparation angles. The layer-dependent QAOA angles were generated using the linear trajectories described in Section 3.4, whereas the mixing evolution was implemented through the composite RX--RY operator defined in Section 3.5.

After classical optimization, the complete output probability distribution was evaluated. For the instances containing 4 to 20 variables, the algorithm then examined the:

\begin{equation}
k = \min\left( 2000,2^{N} \right)
\tag{49}
\end{equation}
highest-probability bitstrings. For the 24-variable instance, the top-k budget was expanded to 500,000 candidates. In all cases, each candidate was mapped to its corresponding binary decision vector, and its feasibility was verified directly through the original condition $A\mathbf{x}\geq\mathbf{1}$.

When at least one feasible candidate was identified among the top-\(k\) bitstrings, the feasible solution with the lowest cardinality was selected, with circuit probability used as the secondary criterion in the event of a tie. If none of the top-\(k\) candidates was feasible, the additive greedy repair described in Section 3.6 was initialized from the highest-probability bitstring.

The evaluation considered metrics associated with both solution quality and variational behavior, including solution cost, feasibility, coverage rate, final energy, probability assigned to the selected bitstring, solution type, optimality gap, and computational time. Solutions were classified as either direct top-\(k\) solutions or greedy-repaired solutions, depending on whether feasibility was obtained directly from the probability-ranked candidates or required the classical repair procedure.

The reference cardinalities supplied by Optimi
\cite{ref30} were used to evaluate solution quality and
guide the empirical selection of circuit depth described
in Section~\ref{sec:circuit-configuration}. Within each
run, variational optimization minimized the expectation
value of the coverage-oriented Hamiltonian, and final
candidate selection used feasibility, cardinality,
and circuit probability. 

The overall experimental configuration is summarized
in Table~\ref{tab:general-configuration}. The following
subsections describe the benchmark instances, Hamiltonian
construction, circuit configuration, classical optimization,
candidate selection, classical reference, and evaluation
metrics.

\begin{table}[!htbp]
\centering
\caption{General experimental configuration.}\label{tab:general-configuration}
\fontsize{8}{10}\selectfont
\renewcommand{\arraystretch}{1.1}
\setlength{\tabcolsep}{3pt}
\begin{tblr}{width=\textwidth,colspec={Q[l,wd=0.27\textwidth] X[l]}}
\toprule
\textbf{Component} & \textbf{Configuration} \\
\midrule
Problems evaluated & SCP and DSP represented by binary covering or domination matrices \\
Algorithm input & Binary matrix $A$ \\
Number of qubits & Equal to the number $N$ of columns of $A$, corresponding to the binary decision variables \\
Cost operator & Coverage-oriented cost Hamiltonian \\
Objective-term weight & 1 \\
Coverage-term weight & $N+1$ (2.0 for the 24-variable instance) \\
State preparation & Trainable probabilistic initialization using $R_Y$ rotations \\
Initial probability & 0.10 (0.28 for the 24-variable instance) \\
Layer parametrization & Linear trajectories for $\gamma_k$ and $\beta_k$ \\
Mixing operator & Composite $R_X$--$R_Y$ mixer \\
Classical optimizer & Adam \\
Maximum number of iterations & 100 (200 for the 24-variable instance) \\
Adam learning rate & 0.02 (0.01 for the 24-variable instance; $\beta_1=0.9$, $\beta_2=0.999$, $\varepsilon=10^{-8}$) \\
Candidate evaluation & Top-$k$ highest-probability bitstrings \\
Number of candidates & $k=\min(2000,2^N)$ for 4--20 variables; $k=500{,}000$ for 24 variables \\
Feasibility condition & $A\mathbf{x}\geq\mathbf{1}$ \\
Post-processing & Explicit feasibility verification and additive greedy repair, when required \\
Total-coverage enforcement & Enabled \\
Classical reference & Optimi \cite{ref30}, when available  \\
Evaluation metrics & Cost, feasibility, coverage rate, final energy, selected-bitstring probability, solution type, optimality gap, and computational time \\
\bottomrule
\end{tblr}
\begin{tablenotes}
\item[$^{\rm a}$] $\beta_1$ and $\beta_2$ denote the exponential decay rates used by the Adam optimizer to estimate the first moment (moving average of the gradients) and the second raw moment (moving average of the squared gradients), respectively. The parameter $\varepsilon$ is a small numerical-stability constant added to the denominator to prevent division by zero.
\end{tablenotes}
\end{table}

\subsection{Benchmark Instances and Input Data}\label{sec:instances}

The benchmark instances used in the experiments were represented by binary matrices \(A \in \{ 0,1\}^{M \times N}\), following the unified formulation introduced in Section 2.3. In this representation, each row corresponds to an element, region, or vertex that must be covered or dominated, whereas each column represents a candidate binary decision variable. An entry \(A_{ij} = 1\) indicates that selecting variable \(x_{j}\) covers or dominates element \(i\). Accordingly, both the Set Covering Problem (SCP) and the Dominating Set Problem (DSP) can be addressed through the common feasibility condition:

\begin{equation}
\begin{matrix}
 & A\mathbf{x} \geq \mathbf{1},\mathbf{x} \in \{ 0,1\}^{N}. & & 
\end{matrix}
\tag{50}
\end{equation}

Seven benchmark instances comprising 4, 9, 12, 16, 18, 20, and 24 subareas were considered. Although the proposed formulation supports rectangular matrices, for which \(M \neq N\), all benchmark matrices evaluated in this study were square, with \(M = N\). Thus, in this particular dataset, each subarea simultaneously corresponds to an element requiring coverage and a candidate location that may be selected. Each binary decision variable \(x_{j}\) was mapped to one qubit in the variational circuit; consequently, the number of qubits required for each instance was equal to the number \(N\) of matrix columns.

The instances were supplied to the framework through structured input files compatible with the format employed by the classical Optimi software \cite{ref30}. Each file contains five initial lines with instance metadata and auxiliary data, followed by the binary coverage matrix beginning on the sixth physical line. During the loading stage, the algorithm extracted the matrix entries and validated their binary values and dimensions before using \(A\) to automatically construct the coverage-oriented cost Hamiltonian, configure the QAOA circuit, and verify the feasibility of the candidate solutions during post-processing.

Table~\ref{tab:benchmark-structure} summarizes the dimensions and structural characteristics of the benchmark instances. The number of nonzero entries indicates the number of active covering or domination relationships represented in \(A\). Matrix density was calculated as:

\begin{equation}
\begin{matrix}
 & \rho(A) = \frac{\sum_{i = 1}^{M}{\sum_{j = 1}^{N}A_{ij}}}{MN} \times 100\%. & & 
\end{matrix}
\tag{51}
\end{equation}

As the instance size increased from 4 to 24 decision variables, the search space grew from \(16\) to \(16,777,216\) possible binary solutions. At the same time, the matrix density generally decreased, indicating that the larger benchmark instances contained proportionally fewer active coverage relationships.

\begin{table}[!htbp]
\centering
\caption{Structural characteristics of the benchmark instances.}\label{tab:benchmark-structure}
\fontsize{8}{10}\selectfont
\renewcommand{\arraystretch}{1.1}
\setlength{\tabcolsep}{3pt}
\begin{tabular*}{\textwidth}{@{\extracolsep{\fill}}ccccccccc@{}}
\toprule
\textbf{Instance} & $\mathbf{M}$ & $\mathbf{N}$ & \textbf{Matrix shape} & \shortstack{\textbf{Nonzero}\\\textbf{entries}} & \shortstack{\textbf{Matrix}\\\textbf{density (\%)}} & \shortstack{\textbf{Number}\\\textbf{of qubits}} & \shortstack{\textbf{Search-space size}\\$\mathbf{2}^{\mathbf{N}}$} & \shortstack{\textbf{Optimi}\\\textbf{reference cost}} \\
\midrule
4  & 4  & 4  & Square & 12  & 75.00 & 4  & 16         & 2 \\
9  & 9  & 9  & Square & 33  & 40.74 & 9  & 512        & 3 \\
12 & 12 & 12 & Square & 46  & 31.94 & 12 & 4,096      & 4 \\
16 & 16 & 16 & Square & 64  & 25.00 & 16 & 65,536     & 4 \\
18 & 18 & 18 & Square & 72  & 22.22 & 18 & 262,144    & 5 \\
20 & 20 & 20 & Square & 82  & 20.50 & 20 & 1,048,576  & 6 \\
24 & 24 & 24 & Square & 100 & 17.36 & 24 & 16,777,216 & 7 \\
\bottomrule
\end{tabular*}
\begin{tablenotes}
\item[$^{\rm a}$] $M$ denotes the number of elements requiring coverage, whereas $N$ denotes the number of candidate binary decision variables and, consequently, the number of qubits. Matrix density corresponds to the proportion of nonzero entries in $A$. The search-space size represents the $2^N$ possible binary decision vectors. The Optimi reference costs were used for comparative
evaluation and empirical circuit-depth selection.
\end{tablenotes}
\end{table}

The QAOA framework and Optimi received the same binary
coverage matrices. The Optimi reference cardinalities
informed the empirical selection of circuit depth.
These cardinalities were not included in the variational
objective or in the final candidate-ranking rule.

\subsection{Automatic Construction of the Coverage-Oriented Cost Hamiltonian}\label{sec:auto-hamiltonian}

The cost Hamiltonian employed in the experiments was automatically constructed from the coverage-oriented quadratic formulation presented in Section 2.4. For each benchmark instance, the binary matrix \(A \in \{ 0,1\}^{M \times N}\) was supplied to the framework and used to calculate the constant, linear, and quadratic coefficients of the corresponding cost function. These coefficients were subsequently mapped onto the identity, single-qubit Pauli-\(Z\), and two-qubit \(Z_{j}Z_{k}\) operators according to the binary-to-Ising transformation defined in Section 2.4.

For the 4-, 9-, 12-, 16-, 18-, and 20-variable experiments, the objective-term weight was fixed at 1, while the coverage-term weight was defined as N + 1. The instance-specific weight used for the 24-variable execution is summarized at the end of Section 4.5.

For this baseline weighting, the quadratic coverage term has a larger energetic contribution than a unit reduction in solution cardinality. Since the cardinality term ranges from 0 to N, setting the coverage-term weight to N + 1 makes a unit change in the quadratic coverage term outweigh the maximum possible variation in the cardinality term. It therefore biases the search toward coverage-compatible states but does not replace explicit feasibility verification.

This energetic weighting was used to guide the variational search toward feasible regions of the solution space. Nevertheless, feasibility was not inferred exclusively from the energy value. As described in Section 3.6, each candidate bitstring was explicitly evaluated using the original matrix-based feasibility condition, and additive greedy repair was applied when no feasible solution was identified among the top-\(k\) candidates.

All coefficients resulting from the quadratic expansion were retained in the energy evaluation, including the constant term represented by the identity operator (I). This term produces a uniform shift in the energy spectrum and therefore affects the reported absolute energy values. In exact arithmetic, it does not alter the ordering of the computational-basis states, the gradients with respect to the variational parameters, or the bitstring corresponding to the minimum-energy solution. Nevertheless, retaining this constant offset may slightly influence the numerical behavior of the classical optimizer because absolute objective values can affect finite-precision calculations, tolerance tests, and stopping criteria. Thus, although the theoretical optimum remains unchanged, the observed convergence or termination behavior may be affected.

\par\noindent\textit{Table~\ref{tab:hamiltonian-parameters}: experimental Hamiltonian parameters.}\par
\begin{table}[!htbp]
\centering
\caption{Parameters employed in the automatic construction of the cost Hamiltonian.}\label{tab:hamiltonian-parameters}
\fontsize{8}{10}\selectfont
\renewcommand{\arraystretch}{1.1}
\setlength{\tabcolsep}{3pt}
\begin{tblr}{width=\textwidth,colspec={Q[l,wd=0.18\textwidth] Q[l,wd=0.29\textwidth] X[l]}}
\toprule
\textbf{Parameter} & \textbf{Experimental setting} & \textbf{Function} \\
\midrule
$\lambda_{cost}$ & $1$ & Weight of the solution-cardinality term \\
$\lambda_{cov}$ & $N+1$ (2.0 for the 24-variable instance) & Weight of the coverage-oriented term \\
$N$ & Number of columns of $A$ & Number of binary variables and qubits \\
Binary-to-Ising mapping & As defined in Section 2.4 & Conversion of binary variables into quantum operators \\
Operator terms & $I$, $Z_j$, and $Z_jZ_k$ & Ising representation of the quadratic cost function \\
Constant term & Retained & Preserves the absolute energy values of the expanded formulation \\
\bottomrule
\end{tblr}
\end{table}

\subsection{QAOA Circuit Configuration}\label{sec:circuit-configuration}

The QAOA circuit for each benchmark instance was constructed using \(N\) qubits, with one qubit assigned to each binary decision variable. The computational-basis states encode the corresponding selection decisions: \(\mid 1\rangle\) indicates that a candidate variable is selected, whereas \(\mid 0\rangle\) indicates that it is not selected.

State preparation followed the trainable probabilistic initialization introduced in Section 3.3. In the baseline configuration, all qubits were initialized from the same sparse probability value of 0.10, providing a uniform initial bias toward solutions with low cardinality. The 24-variable execution used a value of 0.28, as reported at the end of Section 4.5. These values determined the initial RY preparation angles, which remained trainable during classical optimization.

Each QAOA layer comprised cost evolution generated
by the coverage-oriented Hamiltonian, followed by
the composite $R_X$--$R_Y$ mixer. The layer angles
were generated from the four affine coefficients
defined in Section~\ref{sec:linear-trajectory}.
Together with the $N$ trainable state-preparation
angles, these coefficients formed a stored vector
of $N+4$ entries. For $p=1$, the two slope coefficients
were inactive, leaving $N+2$ active parameters.
For $p=2$, all $N+4$ parameters were active.

The circuit depth was selected empirically through a sequential escalation procedure. Each instance was initially evaluated using p = 1, and the depth was increased when the shallower configuration did not recover a feasible solution with the Optimi reference cardinality. Accordingly, p = 1 was retained for the 4-, 9-, 12-, 16-, and 20-variable instances, whereas the reported solutions for the 18- and 24-variable instances were obtained using p = 2. Once the reference cardinality was attained, no further increase in depth was performed. The final 24-variable execution also used other instance-specific settings, as detailed at the end of Section 4.5; therefore, the isolated contribution of circuit depth cannot be determined for this instance.

The optimized QAOA circuit yielded a probability distribution over the \(2^{N}\) computational-basis bitstrings. This distribution was subsequently used in the candidate-ranking and feasibility-verification procedure described in Section 4.5.

\par\noindent\textit{Table~\ref{tab:qaoa-configuration}: experimental circuit configuration.}\par
\begin{table}[!htbp]
\centering
\caption{QAOA circuit configuration used in the experiments.}\label{tab:qaoa-configuration}
\fontsize{8}{10}\selectfont
\renewcommand{\arraystretch}{1.1}
\setlength{\tabcolsep}{3pt}
\begin{tblr}{width=\textwidth,colspec={Q[l,wd=0.28\textwidth] X[l]}}
\toprule
\textbf{Component} & \textbf{Experimental configuration} \\
\midrule
Number of qubits & $N$, equal to the number of binary decision variables \\
Decision encoding & $\lvert 1\rangle$: selected; $\lvert 0\rangle$: not selected \\
State preparation & Trainable probabilistic initialization using $R_Y$ rotations \\
Initial probability & 0.10 (0.28 for the 24-variable instance) \\
Cost evolution & Generated by the coverage-oriented cost Hamiltonian \\
Mixing evolution & Composite $R_X$--$R_Y$ mixer \\
Layer parametrization & Linear trajectories for the cost and mixing angles \\
Trajectory coefficients &
$a_{\gamma}$, $b_{\gamma}$, $a_{\beta}$, and $b_{\beta}$ \\
Active variational parameters &
$N+2$ for $p=1$; $N+4$ for $p=2$ \\
Circuit depth & $p=1$ for 4, 9, 12, 16, and 20 variables; $p=2$ for 18 and 24 variables \\
Circuit output & Probability distribution over computational-basis bitstrings \\
\bottomrule
\end{tblr}
\end{table}

\subsection{Classical Optimization Procedure}\label{sec:classical-optimization}

The classical optimizer adjusted the circuit parameters
to minimize the expectation value of the coverage-oriented
cost Hamiltonian. The parameter vector contained the
$N$ state-preparation angles and the four affine
coefficients controlling the layer angles. As detailed
in Section~\ref{sec:linear-trajectory}, this representation
contained $N+2$ active parameters for $p=1$ and $N+4$
for $p=2$.

For the 4, 9, 12, 16, 18, and 20 variable instances, the Adam optimizer was used with a learning rate of 0.02 and a maximum budget of 100 iterations. An early-stopping criterion terminated optimization when the objective value failed to improve by more than $10^{-5}$ over 30 consecutive iterations. The 24 variable execution instead used a learning rate of 0.01 and a 200 iteration budget, with convergence monitoring activated only after 150 iterations, using a tolerance of $10^{-6}$ and a patience of 40 iterations.

At each iteration, the expectation value of the cost Hamiltonian was evaluated and recorded. The resulting energy history was subsequently used to examine the convergence behavior of the variational procedure. During optimization, the framework retained the parameter vector associated with the lowest energy identified. The parameters generated by the final Adam update were also evaluated and retained whenever they produced a lower objective value. The final probability distribution over the computational-basis bitstrings was therefore obtained using the best parameter vector identified throughout the optimization process. This distribution was subsequently processed according to the candidate-selection and feasibility-verification procedure described in Section 4.5.

The experiments were implemented in Python using PennyLane and its default.qubit simulator. All executions were performed on the Euler computational cluster at the L4R1S4 Laboratory, School of Chemical Engineering, University of Campinas. The computational environment comprised Ubuntu 24.04.4 LTS running on an x86-64 architecture, two AMD EPYC 9534 processors with 64 cores each, and 125 GiB of RAM.

The software environment, optimizer family, candidate-selection rule, feasibility criterion, and repair procedure were common to all experiments. The initialization, learning rate, coverage weight, iteration budget, convergence settings, and top-k budget used for the 24-variable instance differed from the baseline configuration, as summarized in Section 4.5.

\subsection{Probability Evaluation, Top-\texorpdfstring{$k$}{k} Selection, and Greedy Repair}\label{sec:probability-evaluation}

After classical optimization, the best retained parameter
vector was used to evaluate the complete probability
distribution over computational-basis bitstrings.
Probabilities were obtained directly from the ideal
statevector simulator, without finite-shot measurement
sampling. Each bitstring represented a binary decision
vector, with $1$ indicating selection and $0$ indicating
nonselection.

Candidates were ranked in descending order of their
exact circuit probabilities. For the instances containing
4--20 variables, the framework examined
$k=\min(2000,2^N)$ candidates. For the 24-variable
instance, the budget was 500,000 candidates.

For the 4- and 9-variable instances, this rule includes
all $2^N$ possible bitstrings. The minimum cardinalities
returned for these two instances therefore follow from
exhaustive classical candidate evaluation. For the
larger instances, feasibility and cardinality were
evaluated within the selected probability-ranked subset.

For each candidate, the solution cardinality and coverage were computed directly from its binary representation, and feasibility was verified using the original matrix-based coverage condition defined in Section 2.3. When at least one feasible solution was found among the top-\(k\) candidates, the candidate with the smallest cardinality was selected. Circuit probability was used as a secondary criterion when multiple feasible candidates had the same cardinality.

If no feasible solution was identified, the additive greedy-repair procedure described in Section 3.6 was applied to the most probable bitstring. At each iteration, the unselected variable providing the largest marginal coverage gain over the currently uncovered elements was added to the solution. The procedure continued until complete coverage was achieved or no remaining variable could increase coverage. The final result was classified as a directly feasible QAOA solution, a greedily repaired solution, or an infeasible solution when repair could not establish complete coverage.

The instances containing 4, 9, 12, 16, 18, and 20 variables were evaluated using the baseline configuration: uniform initial probability of 0.10, learning rate of 0.02, maximum budget of 100 iterations, coverage-term weight of N + 1, and k = min(2000, $2^N$). The final 24-variable execution used an instance-specific configuration identified through preliminary testing: p = 2, uniform initial probability of 0.28, learning rate of 0.01, coverage-term weight of 2.0, maximum budget of 200 iterations, and a top-k budget of 500,000 candidates. For this execution, convergence monitoring was activated only after 150 iterations, using a tolerance of $10^{-6}$ and a patience of 40 iterations. Consequently, circuit depth was not the only configuration parameter that differed for the 24-variable instance, and its final performance must be interpreted as the result of the combined configuration rather than attributed exclusively to the additional QAOA layer.

\begin{center}
\begin{minipage}{0.96\textwidth}
\noindent\textbf{Algorithm 1. Top-$k$ candidate selection and greedy repair}\label{alg:top-k-repair}\par
\fontsize{8}{10}\selectfont
\textbf{Input:} probability distribution $P$, coverage matrix $A$, and maximum number of candidates $k$\par
\textbf{Output:} final bitstring $\mathbf{b}_{final}$, selected-variable set $S_{final}$, final cardinality, feasibility status, and solution type
\begin{enumerate}[label=\arabic*.]
\item Rank the bitstrings in descending order of probability.
\item Retain the first $\min(k,2^N)$ candidates.
\item For each retained bitstring:
  \begin{enumerate}[label=\roman*.]
  \item convert the bitstring into a binary decision vector;
  \item compute its cardinality;
  \item verify complete coverage using the original matrix $A$.
  \end{enumerate}
\item If one or more candidates are feasible:
  \begin{enumerate}[label=\roman*.]
  \item select the feasible candidate with the smallest cardinality;
  \item in the event of a tie, select the candidate with the highest probability;
  \item classify the result as a directly feasible QAOA solution.
  \end{enumerate}
\item Otherwise:
  \begin{enumerate}[label=\roman*.]
  \item initialize the repair procedure with the most probable bitstring;
  \item while uncovered elements remain, add the unselected variable with the largest marginal coverage gain;
  \item stop if complete coverage is achieved or no positive coverage gain is possible;
  \item classify the result as repaired if complete coverage is achieved, and as infeasible otherwise.
  \end{enumerate}
\item Return the final solution and its classification.
\end{enumerate}
\end{minipage}
\end{center}

\subsection{Classical Reference}\label{sec:classical-reference}

The solutions generated by the hybrid QAOA framework were compared with those obtained using Optimi \cite{ref30}, a classical optimization software employed at the L4R1S4 Laboratory. Optimi is based on the Balas algorithm and uses a branch-and-bound procedure to solve binary optimization problems.

All benchmark instances evaluated with the proposed framework were independently reproduced in Optimi. Both approaches received the same binary coverage matrix \(A\) as input, ensuring that the comparison was conducted using identical problem instances and the same matrix-based representation.

The Optimi results provided reference cardinalities for
evaluating solution quality and selecting circuit depth,
as described in Section~\ref{sec:circuit-configuration}.
The Optimi solution vectors were not used to initialize
the quantum state, update the variational parameters,
rank candidate bitstrings, or guide greedy repair.
The reported results therefore describe performance
under configurations selected with knowledge of the
reference cardinalities.

\subsection{Evaluation Metrics}\label{sec:evaluation-metrics}

The proposed framework was evaluated using metrics related to solution quality, constraint satisfaction, variational performance, probabilistic relevance, comparative performance, and computational cost. The final Hamiltonian energy alone does not determine feasibility or cardinality.

The primary solution-quality metric was the final cardinality. For the SCP, this metric corresponds to the number of selected subsets, whereas for the DSP it represents the number of vertices belonging to the dominating set. In the benchmark instances considered in this study, it corresponds to the number of selected subareas.

Feasibility was verified using the original matrix-based coverage condition defined in Section 2.3. The coverage rate was additionally calculated as:

\begin{equation}
R_{cov}\left( \mathbf{x} \right) = \frac{1}{M}\sum_{i = 1}^{M}\mathbb{I}\left\lbrack (A\mathbf{x})_{i} \geq 1 \right\rbrack,
\tag{52}
\end{equation}
where \(M\) denotes the number of elements to be covered and \(\mathbb{I}\lbrack \cdot \rbrack\) is the indicator function. A solution was classified as feasible when \(R_{cov} = 1\), indicating complete satisfaction of the coverage or domination constraints.

The final Hamiltonian energy corresponded to the expectation value obtained using the best parameter vector retained during the classical optimization procedure. This metric was used to characterize the variational optimization behavior but was not considered a substitute for the direct verification of feasibility and solution cardinality.

The probability associated with the selected candidate was also recorded. For a directly feasible QAOA solution, this value corresponded to the probability of the selected bitstring in the final distribution. For a repaired solution, the reported probability refers
to the bitstring used to initialize greedy repair and
therefore characterizes the candidate before repair.

The result was also classified according to the procedure through which it was obtained: directly feasible when selected from the top-\(k\) candidates, repaired when feasibility was achieved through greedy post-processing, or infeasible when complete coverage could not be established.

For each benchmark instance, the cardinality returned by the hybrid framework was compared with the corresponding Optimi reference value using the relative gap:

\begin{equation}
{Gap}(\%) = \frac{C_{QAOA} - C_{Optimi}}{C_{Optimi}} \times 100,
\tag{53}
\end{equation}
where \(C_{QAOA}\) denotes the cardinality of the final solution returned by the hybrid framework and \(C_{Optimi}\) denotes the cardinality of the corresponding reference solution obtained with Optimi. A gap of \(0\%\) indicates that both approaches returned solutions with the same cardinality. A positive gap indicates that the hybrid framework selected more variables than Optimi, whereas a negative gap indicates that it returned a lower-cardinality solution than the classical reference.

The total computation time was measured in seconds and included instance loading, Hamiltonian construction, classical optimization, evaluation of the final probability distribution, candidate ranking, feasibility verification, and post-processing.

\par\noindent\textit{Table~\ref{tab:evaluation-metrics}: evaluation metrics.}\par
\begin{table}[!htbp]
\centering
\caption{Metrics used to evaluate the hybrid framework.}\label{tab:evaluation-metrics}
\fontsize{8}{10}\selectfont
\renewcommand{\arraystretch}{1.1}
\setlength{\tabcolsep}{3pt}
\begin{tblr}{width=\textwidth,colspec={Q[l,wd=0.22\textwidth] Q[l,wd=0.31\textwidth] X[l]}}
\toprule
\textbf{Metric} & \textbf{Definition} & \textbf{Interpretation} \\
\midrule
Final cardinality & Number of variables in the final solution & Combinatorial cost of the returned solution \\
Feasibility & Original coverage condition defined in Section 2.3 & Satisfaction of all coverage or domination constraints \\
Coverage rate & $R_{cov}$ & Proportion of elements covered by the solution \\
Final Hamiltonian energy & $\langle H_C\rangle$ & Objective value associated with the retained parameter vector \\
Associated probability & $P(\mathbf{b})$ & Probability of the selected bitstring or of the bitstring used to initialize repair \\
Solution type & Directly feasible, repaired, or infeasible & Procedure through which the final result was obtained \\
Relative gap & $\dfrac{C_{QAOA}-C_{Optimi}}{C_{Optimi}}\times 100$ & Difference in cardinality relative to the classical reference \\
Total computation time & Seconds & End-to-end computational cost of the framework \\
\bottomrule
\end{tblr}
\end{table}

Together, these metrics provide a multidimensional assessment of the proposed framework, encompassing combinatorial solution quality, constraint satisfaction, variational behavior, probabilistic relevance, comparative performance, and computational cost.

\section{Results and Discussion}\label{sec:results}

This section presents and discusses the results obtained by applying the hybrid QAOA framework to the benchmark coverage instances. The analysis considers the quality and feasibility of the returned solutions, their cardinality relative to the Optimi classical reference, the convergence behavior of the variational optimization, and the computational time required by the simulations.

Because the investigated problems contain explicit coverage constraints, performance cannot be assessed solely from the final Hamiltonian energy. Although this quantity reflects the variational optimization process, the feasibility and combinatorial quality of each solution must be verified directly using the original coverage matrix.

The discussion is organized around three main aspects: the overall performance of the framework relative to the classical reference, the convergence behavior observed during the simulations, and the composition of the final solutions in terms of the selected subareas. Particular attention is given to the 18 and 24 subarea instances, whose reported solutions were obtained using configurations that differed from the shallower baseline. For the 24 subarea instance, these differences included circuit depth and other optimization settings.

\subsection{Overall Solution Quality}\label{sec:overall-quality}

The overall performance of the hybrid QAOA framework was evaluated using benchmark instances containing 4, 9, 12, 16, 18, 20, and 24 subareas. The 24 subarea instance represented the largest problem considered in the full simulation experiments conducted in this study. For each instance, the final solution was assessed in terms of cardinality, feasibility, coverage rate, associated probability, solution type, Hamiltonian energy, computation time, and relative gap with respect to the corresponding Optimi reference.

The framework returned directly feasible solutions with complete coverage for all seven benchmark instances. The final cardinalities obtained for the 4, 9, 12, 16, 18, 20, and 24 subarea instances were 2, 3, 4, 4, 5, 6, and 7, respectively. These values were identical to the corresponding Optimi-certified optimal cardinalities, resulting in a relative gap of 0\% in every case. For the 4- and 9-variable instances, the candidate budget included
all \(2^N\) bitstrings. These two cases therefore verify the
implementation: the selection procedure recovers a minimum cover
regardless of the probability ordering. Because none of the solutions required greedy repair, the reported optimal cardinalities cannot be attributed to the classical addition of variables during post-processing. The influence of the adopted circuit and optimization configurations is discussed in Section~\ref{sec:optimization-depth-coverage}

The relative gap provides a direct comparison between the cardinalities returned by the two approaches. A gap of \(0\%\) indicates that the hybrid framework and Optimi selected the same number of subareas, although the specific subareas included in their solutions may differ. This distinction is relevant because coverage problems can admit multiple solutions with identical cardinality. A positive gap indicates that the hybrid framework required more subareas than the classical reference. Consequently, the gap evaluates equivalence in cardinality rather than equality between the selected configurations.

The experiments were limited to a maximum of 24 subareas because the size of the computational-basis state space grows exponentially with the number of binary variables. An instance with \(N\) variables contains \(2^{N}\) possible bitstrings; therefore, the 24 subarea instance comprises \(2^{24} = 16,777,216\) computational-basis states. Although the framework does not explicitly enumerate all configurations during variational optimization, full statevector simulation and evaluation of the final probability distribution become increasingly demanding as \(N\) grows. This limitation is particularly relevant because repeated circuit evaluations are required throughout the classical optimization procedure.

Accordingly, the reported results characterize the behavior of the proposed framework under full statevector simulation and should not be interpreted as evidence of scalability to substantially larger instances. Future work should investigate larger problems using more scalable simulation strategies, sampling-based probability estimation, distributed computational resources, and quantum hardware, while also accounting for finite-shot effects and device noise.

\subsection{Variational Optimization, QAOA Depth, and Coverage Patterns}
\label{sec:optimization-depth-coverage}

The quantitative performance of the hybrid QAOA framework was presented in the preceding section. The present analysis focuses on the relationship among the variational optimization behavior, the adopted circuit depth, and the structural characteristics of the final coverage solutions. Figures 3--9 provide an integrated representation of these aspects for the instances containing 4, 9, 12, 16, 18, 20, and 24 subareas, respectively.
In the figure panels, the coverage matrix $A$ is
denoted by $M$; accordingly, the displayed vector
$Mx$ corresponds to $A\mathbf{x}$ in the manuscript.

Each figure contains three complementary panels. Panel (a) presents the spatial arrangement of the subareas and candidate positions, highlighting the selected set. Panel (b) shows the corresponding coverage matrix, the binary decision vector \(x\), and the resulting row-wise coverage vector \(Mx\), thereby providing an explicit verification of feasibility through the condition \(Mx \geq \mathbf{1}\). Panel (c) presents the evolution of the Hamiltonian expectation value throughout the classical optimization iterations. The summary bar reports the QAOA depth, selected bitstring, objective value, coverage percentage, repair status, and probability associated with the retained candidate. This integrated representation directly connects the continuous variational optimization process with the resulting discrete coverage solution.

All energy trajectories exhibited a substantial overall reduction in the Hamiltonian expectation value, indicating that the Adam optimizer progressively identified parameter configurations associated with lower energies. The most pronounced reductions generally occurred during the initial iterations, although temporary increases and local oscillations were also observed. This nonmonotonic behavior is compatible with the iterative parameter updates performed by Adam because the energy recorded at each iteration does not necessarily correspond to the best accumulated value obtained up to that point.

\begin{figure}[!htbp]
\centering
\includegraphics[width=\textwidth]{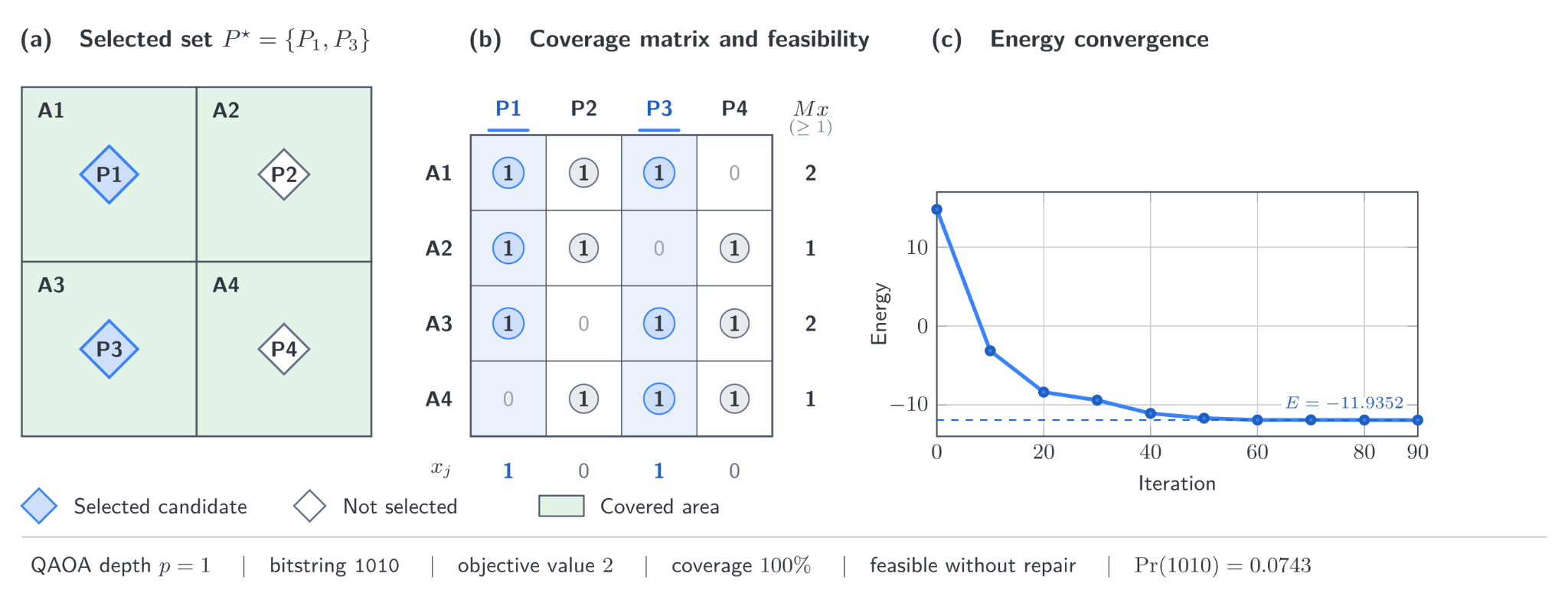}
\caption{Integrated representation of the hybrid QAOA result for the 4 subarea instance obtained using (p=1): (a) selected candidate set and spatial coverage layout; (b) coverage matrix, decision vector (x), row-wise coverage vector (Mx), and feasibility verification; and (c) evolution of the Hamiltonian expectation value during the variational optimization.}
\label{4sub}
\end{figure}%

\begin{figure}[!htbp]
\centering
\includegraphics[width=\textwidth]{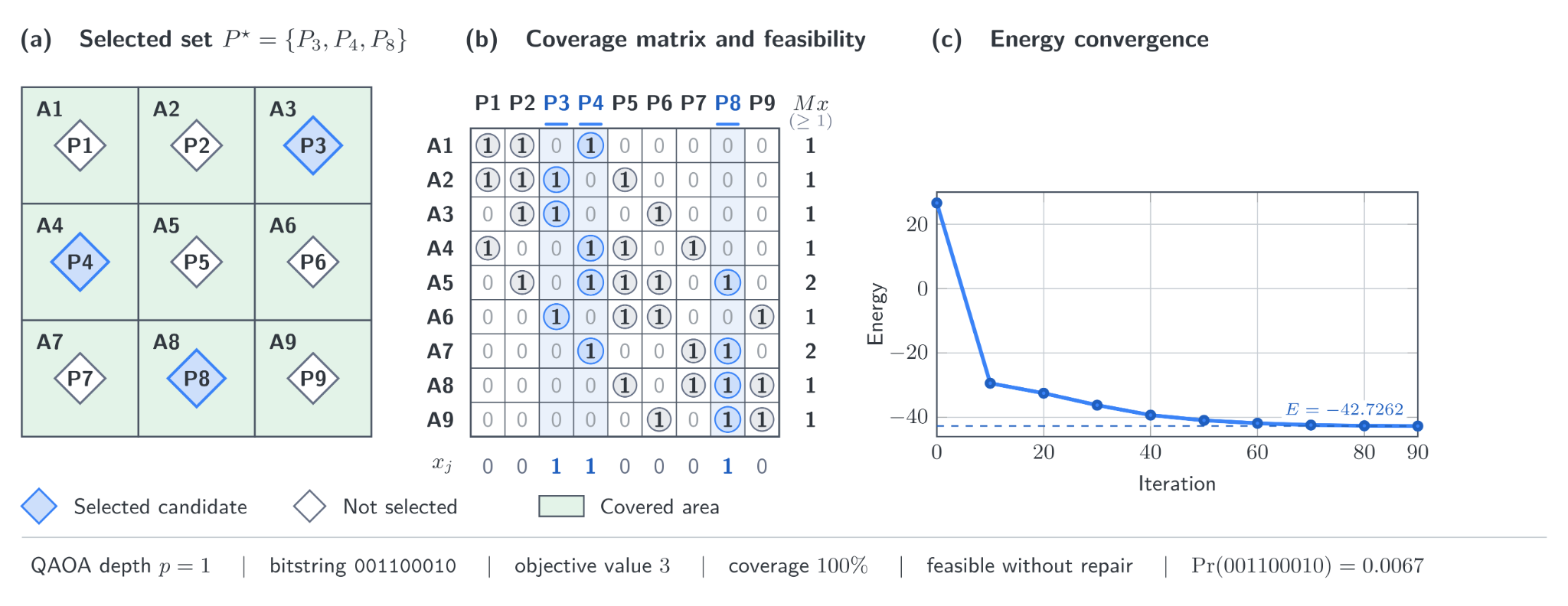}
\caption{Integrated representation of the hybrid QAOA result for the 9 subarea instance obtained using (p=1): (a) selected candidate set and spatial coverage layout; (b) coverage matrix, decision vector (x), row-wise coverage vector (Mx), and feasibility verification; and (c) evolution of the Hamiltonian expectation value during the variational optimization.}
\label{9sub}
\end{figure}

The 4 and 9 subarea instances exhibited the clearest stabilization behavior within their 100 iteration budgets. In both cases, the rate of energy reduction decreased during the final iterations, although small local variations remained. By contrast, the trajectories for the 12, 16, 18, and 20 subarea instances continued to decrease near the end of their respective 100 iteration runs. Consequently, the adopted iteration budget was reached before clear numerical stabilization could be established for these instances.

\begin{figure}[!htbp]
\centering
\includegraphics[width=\textwidth]{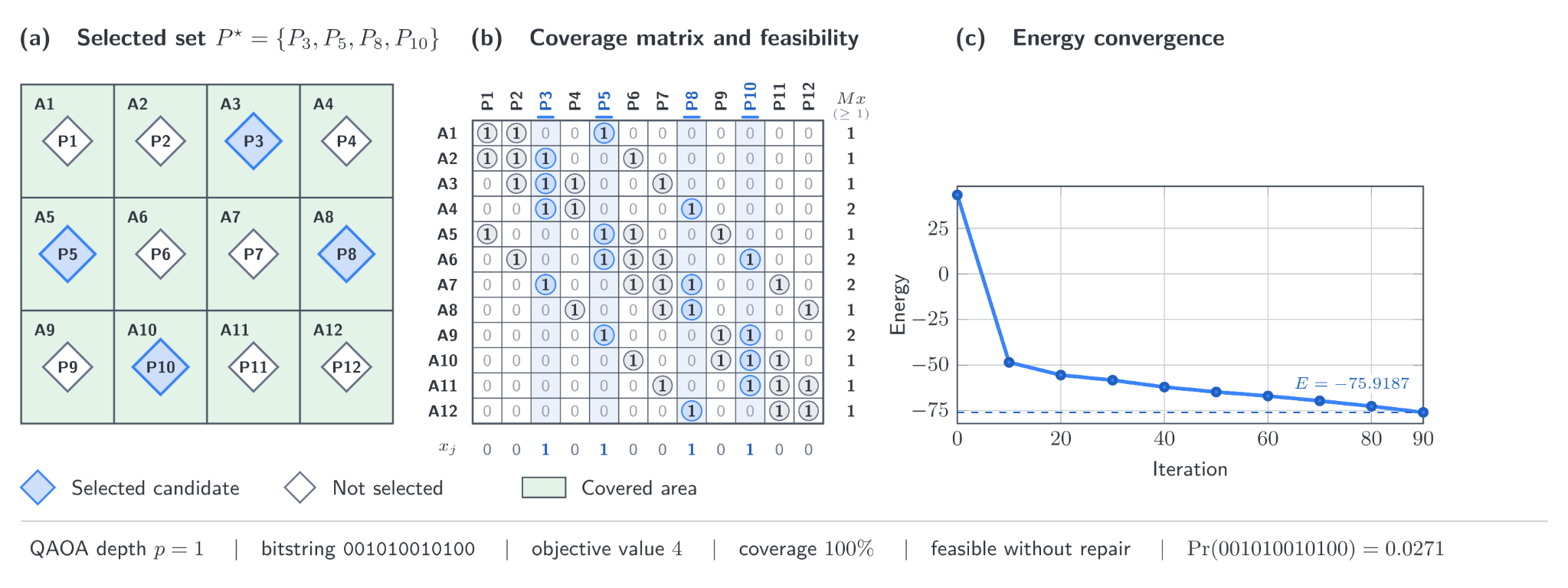}
\caption{Integrated representation of the hybrid QAOA result for the 12 subarea instance obtained using (p=1): (a) selected candidate set and spatial coverage layout; (b) coverage matrix, decision vector (x), row-wise coverage vector (Mx), and feasibility verification; and (c) evolution of the Hamiltonian expectation value during the variational optimization.}
\label{12sub}
\end{figure}%

\begin{figure}[!htbp]
\centering
\includegraphics[width=\textwidth]{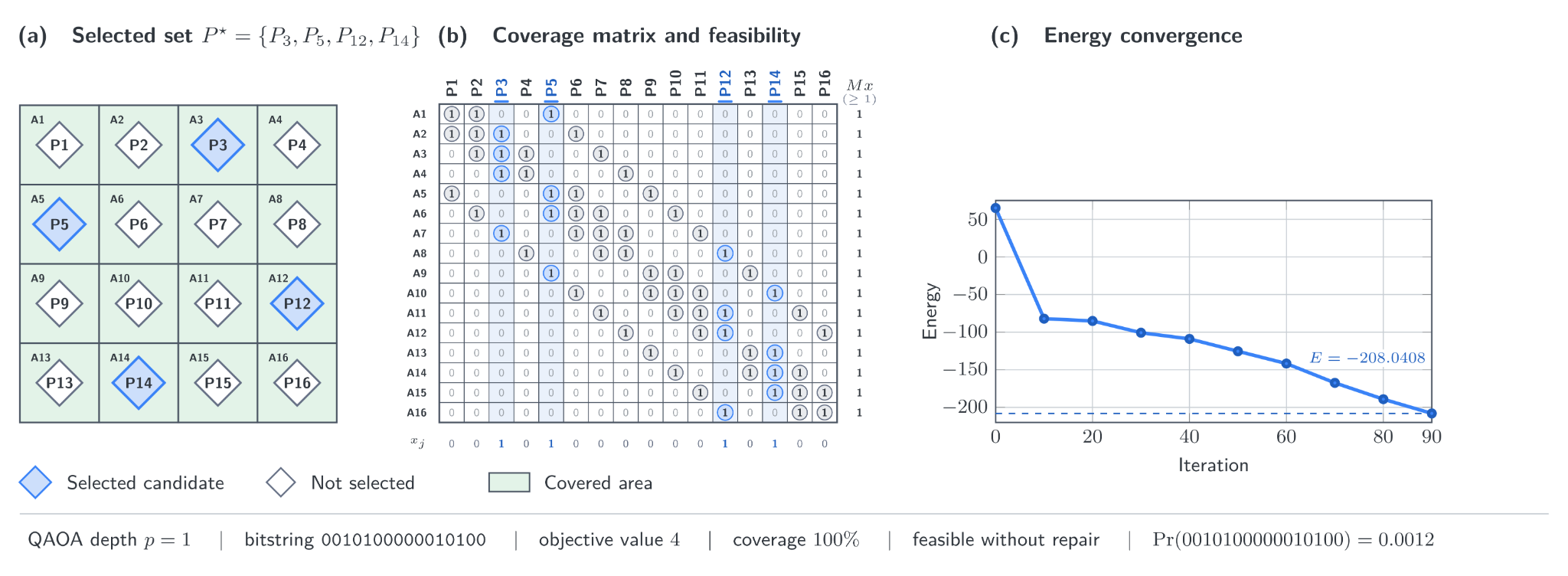}
\caption{Integrated representation of the hybrid QAOA result for the 16 subarea instance obtained using (p=1): (a) selected candidate set and spatial coverage layout; (b) coverage matrix, decision vector (x), row-wise coverage vector (Mx), and feasibility verification; and (c) evolution of the Hamiltonian expectation value during the variational optimization.}
\label{16sub}
\end{figure}%

\begin{figure}[!htbp]
\centering
\includegraphics[width=\textwidth]{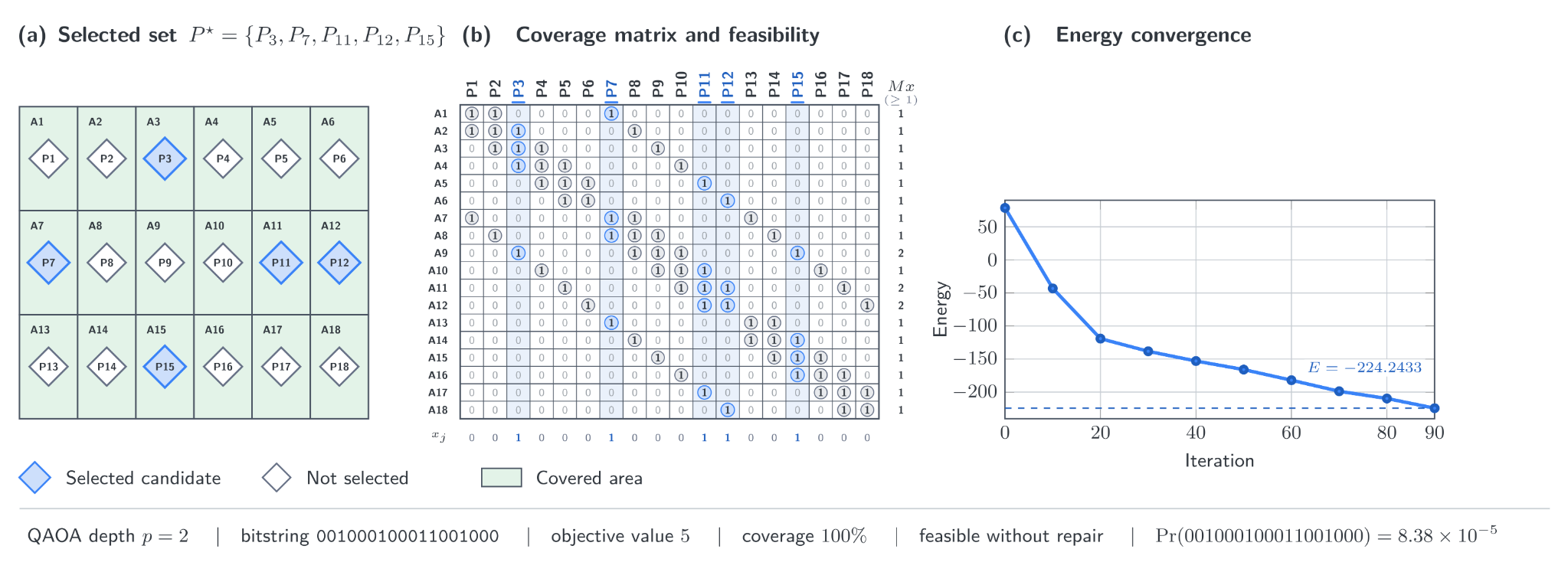}
\caption{Integrated representation of the hybrid QAOA result for the 18 subarea instance obtained using (p=2): (a) selected candidate set and spatial coverage layout; (b) coverage matrix, decision vector (x), row-wise coverage vector (Mx), and feasibility verification; and (c) evolution of the Hamiltonian expectation value during the variational optimization.}
\label{18sub}
\end{figure}%

\begin{figure}[!htbp]
\centering
\includegraphics[width=\textwidth]{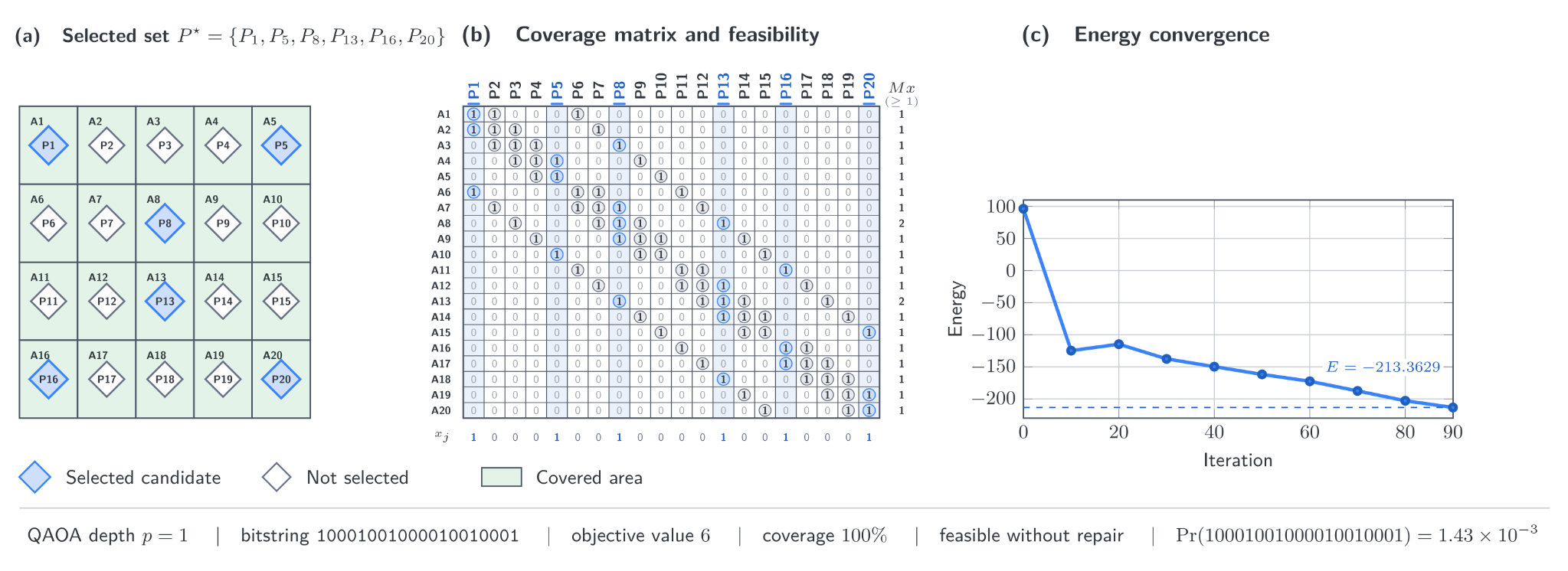}
\caption{Integrated representation of the hybrid QAOA result for the 20 subarea instance obtained using (p=1): (a) selected candidate set and spatial coverage layout; (b) coverage matrix, decision vector (x), row-wise coverage vector (Mx), and feasibility verification; and (c) evolution of the Hamiltonian expectation value during the variational optimization.}
\label{20sub}
\end{figure}%

The 24 subarea instance was evaluated using a larger budget of 200 iterations. Its Hamiltonian expectation value decreased from 12.466928 at the initial evaluation to a final retained value of \(-30.873338\). The trajectory remained downward-trending through the final iterations, and the complete iteration budget was executed. Therefore, the result demonstrates continued variational improvement but does not establish numerical convergence under the adopted stopping criteria.

\begin{figure}[!htbp]
\centering
\includegraphics[width=\textwidth]{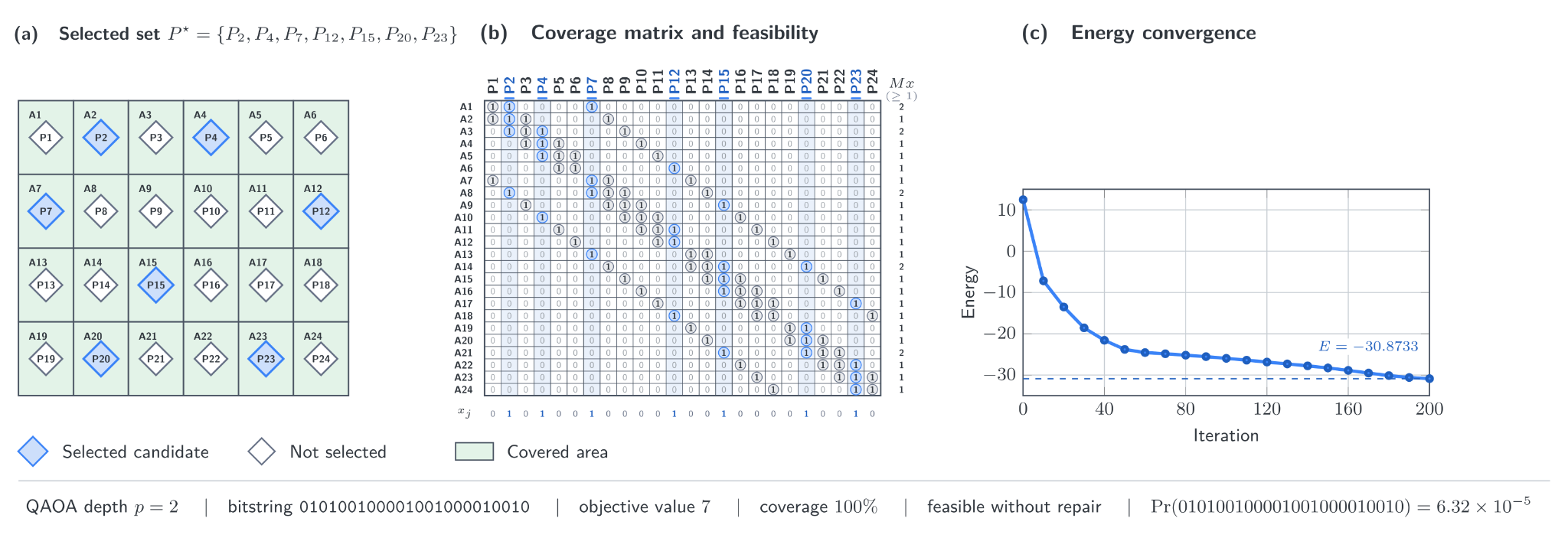}
\caption{Integrated representation of the hybrid QAOA result for the 24 subarea instance obtained using (p=2) and an instance-specific 200 iteration configuration: (a) selected candidate set and spatial coverage layout; (b) coverage matrix, decision vector (x), row-wise coverage vector (Mx), and feasibility verification; and (c) evolution of the Hamiltonian expectation value during the variational optimization.}
\label{24sub}
\end{figure}%

Circuit depth was selected empirically through a sequential procedure. Each instance was initially evaluated using \(p=1\), and the depth was increased when the shallower configuration did not recover a feasible solution with the Optimi reference cardinality. Accordingly, \(p=1\) was retained for the 4, 9, 12, 16, and 20 subarea instances, whereas the reported solutions for the 18 and 24 subarea instances were obtained using \(p=2\). Once the reference cardinality was attained, no further increase in depth was performed.

This procedure was intended to identify an adequate configuration for each instance rather than to characterize performance systematically as a function of \(p\). Moreover, the final 24 subarea execution also employed an increased iteration budget, an expanded top-\(k\) analysis, and adjusted values of the learning rate, initialization probability, and coverage weight. Therefore, the contribution of circuit depth cannot be isolated from the other configuration changes for this instance. The present experiments consequently establish neither a causal nor a monotonic relationship between circuit depth and performance. Instead, they indicate that the configuration required to recover the reference cardinality was instance dependent.

The matrix representations in panel (b) provide a direct connection between the selected candidate set and the original covering constraints. The highlighted columns identify the selected variables, whereas the circled unit entries indicate their contributions to the coverage of individual rows. The resulting values in \(Mx\) confirm whether each subarea is covered at least once. Rows with values greater than one additionally reveal overlapping coverage produced by multiple selected candidates.

These representations also illustrate that feasibility does not require a one-to-one correspondence between selected candidates and subareas. A single selected variable may contribute to the coverage of several matrix rows, while an individual row may be covered by more than one selected variable. The relevance of a candidate is therefore determined by its combined contribution to the coverage structure rather than solely by its spatial position in panel (a).

The selected configurations may differ from those returned by Optimi even when both approaches produce feasible solutions with identical cardinality. Such differences do not indicate inferior performance because a coverage instance may admit multiple solutions with the same optimal objective value. Agreement between the hybrid framework and the classical reference should therefore be assessed in terms of feasibility and cardinality rather than exact correspondence between the selected variable indices.

The integrated figures reinforce the distinction between variational energy behavior and final combinatorial performance. Although some energy trajectories had not clearly stabilized when their iteration budgets were exhausted, the corresponding matrix panels demonstrate that the retained bitstrings satisfy the original coverage constraints. Energy reduction alone should therefore not be interpreted as evidence of feasibility or combinatorial optimality; these properties must be established through explicit evaluation of the discrete solution.

Increasing \(p\) may expand the family of states represented by the ansatz, but it also increases circuit-evaluation cost and the difficulty of the classical optimization. On quantum hardware, deeper circuits would additionally increase exposure to decoherence and accumulated gate errors. Circuit depth should therefore be treated as an instance-dependent hyperparameter whose adequacy is evaluated from the final combinatorial solution rather than inferred exclusively from problem size or from the energy trajectory.

\subsection{Feasibility, Top-\texorpdfstring{$k$}{k} Selection and Repair Mechanism}\label{sec:feasibility-repair}

The output of the QAOA circuit is a probability distribution over candidate bitstrings rather than a single deterministic solution. Therefore, the final solution was not selected solely from the highest-probability state. Instead, the framework evaluated up to k = min(2000, $2^N$) probability-ranked bitstrings for the 4 to 20 variable instances and up to k = 500,000 for the 24 variable instance, as described in Section 4.5. This strategy exploits the information contained in the broader output distribution because the feasible candidate with the lowest cardinality does not necessarily correspond to the most probable bitstring.

Each candidate bitstring was converted into its corresponding binary decision vector and evaluated against the original coverage constraints defined by the input matrix. When one or more feasible candidates were identified among the top-\(k\) states, the candidate with the lowest cardinality was selected, with probability used as a secondary criterion in the event of a tie. If no feasible candidate was found, the greedy repair mechanism was applied. This procedure iteratively adds the unselected variable with the greatest marginal coverage gain until all constraints are satisfied.

Table~\ref{tab:feasibility-results} summarizes the feasibility and post-processing results. The columns referring to the selected QAOA candidate describe the solution identified by the top-\(k\) procedure before any possible greedy modification. The final columns describe the solution returned after post-processing. If the selected QAOA candidate is already feasible, the initial and final bitstrings and cardinalities are identical. When repair is required, the final cardinality may increase because additional variables must be selected to cover the remaining uncovered subareas. For a repaired solution, the reported probability refers
to the bitstring used to initialize greedy repair and
therefore characterizes the candidate before repair.
Each reported probability characterizes an individual
circuit candidate. It should not be interpreted as the
summed probability of all optimal feasible solutions
or as an empirical success rate from repeated runs.

\begin{table}[!htbp]
\centering
\caption{Feasibility and post-processing results for the solutions selected from the QAOA output distributions.}\label{tab:feasibility-results}
\fontsize{8}{10}\selectfont
\renewcommand{\arraystretch}{1.1}
\setlength{\tabcolsep}{2pt}
\resizebox{\textwidth}{!}{%
\begin{tabular}{@{}cclcclccc@{}}
\toprule
\textbf{Instance} & \shortstack{\textbf{Repair}\\\textbf{applied}} & \shortstack{\textbf{Selected QAOA}\\\textbf{bitstring}} & \shortstack{\textbf{QAOA}\\\textbf{cardinality}} & \shortstack{\textbf{QAOA}\\\textbf{coverage}} & \shortstack{\textbf{Final post-processed}\\\textbf{bitstring}} & \shortstack{\textbf{Final}\\\textbf{cardinality}} & \shortstack{\textbf{Final}\\\textbf{coverage}} & \shortstack{\textbf{Associated}\\\textbf{probability}} \\
\midrule
4 subareas  & No & \texttt{1010}                     & 2 & 100\% & \texttt{1010}                     & 2          & 100\% & 0.074294 \\
9 subareas  & No & \texttt{001100010}                & 3 & 100\% & \texttt{001100010}                & 3          & 100\% & 0.006653 \\
12 subareas & No & \texttt{001010010100}             & 4 & 100\% & \texttt{001010010100}             & 4          & 100\% & 0.027130 \\
16 subareas & No & \texttt{0010100000010100}         & 4 & 100\% & \texttt{0010100000010100}         & 4          & 100\% & 0.001226 \\
18 subareas & No & \texttt{001000100011001000}       & 5 & 100\% & \texttt{001000100011001000}       & 5          & 100\% & 0.000084 \\
20 subareas & No & \texttt{10001001000010010001}     & 6 & 100\% & \texttt{10001001000010010001}     & 6          & 100\% & 0.001433 \\
24 subareas & No & \texttt{010100100001001000010010} & 7 & 100\% & \texttt{010100100001001000010010} & \textbf{7} & 100\% & 0.000063 \\
\bottomrule
\end{tabular}
}%
\end{table}

For all seven benchmark instances, a feasible final solution was identified directly among the evaluated top-\(k\) candidates. Consequently, the greedy repair mechanism was not activated in any of the reported experiments. The selected QAOA candidates already achieved \(100\%\) coverage, and their bitstrings and cardinalities therefore remained unchanged during post-processing. Under these experimental conditions, the classical stage performed candidate evaluation, feasibility verification, and final selection, but it did not construct feasibility by adding variables.

The results for the 16 and 18 subarea instances particularly demonstrate the relevance of evaluating more than the highest-probability state. For the 16 subarea instance, the selected bitstring was 0010100000010100, corresponding to \(P_{3}\), \(P_{5}\), \(P_{12}\), and \(P_{14}\). Although its associated probability was only 0.001226, this candidate achieved complete coverage with a cardinality of 4. For the 18 subarea instance, the \(p = 2\) configuration returned the bitstring 001000100011001000, corresponding to \(P_{3}\), \(P_{7}\), \(P_{11}\), \(P_{12}\), and \(P_{15}\). This candidate achieved complete coverage and the Optimi reference cardinality of 5 despite an associated probability of approximately \(8.4 \times 10^{- 5}\). These cases show that low-probability states may still contain combinatorially competitive solutions and that circuit probability alone does not determine solution quality.

For the 24 subarea instance, the selected bitstring was 010100100001001000010010, corresponding to positions P2, P4, P7, P12, P15, P20, and P23. This candidate achieved complete coverage with a cardinality of 7 and an associated probability of $6.3153 \times 10^{-5}$.This was the highest-probability optimal cover and ranked 1,396th
in the exact statevector distribution. For this trained circuit,
the cutoff of \(k=2{,}000\) used for the smaller instances would
therefore also have recovered an optimal cover.

Among the 500,000 probability-ranked bitstrings evaluated for this instance, 113,373 were feasible, including 64 candidates with the Optimi-certified optimal cardinality of 7. The cumulative probability of the evaluated top-k set was 0.99976943. Across the complete benchmark set, the probability assigned to the selected optimal candidate ranged from approximately $6.3 \times 10^{-5}$ for the 24-subarea instance to 0.074294 for the 4-subarea instance. These results demonstrate that candidate probability and combinatorial quality are not necessarily aligned and reinforce the importance of cardinality-based ranking followed by explicit feasibility verification.

Overall, the results highlight the distinct roles of quantum candidate generation, classical top-\(k\) selection, and greedy feasibility repair. In the reported experiments, QAOA generated at least one directly feasible candidate attaining the Optimi reference cardinality for every instance, while the classical procedure selected the preferred candidate according to feasibility, cardinality, and probability criteria. The greedy repair mechanism remained available as a robustness procedure but was not activated in this experimental set. Its empirical contribution therefore cannot be assessed from the present results. Nevertheless, the feasibility and reference-level cardinalities reported here cannot be attributed to greedy repair, since no additional variables were introduced during post-processing.

\subsection{Comparison with the Classical Reference}\label{sec:comparison}

The quality of the solutions returned by the hybrid
QAOA framework was evaluated against the reference
cardinalities obtained using Optimi. Both methods
received the same binary coverage matrices. The
reference cardinalities were used to calculate the
relative gaps and also informed the empirical
circuit-depth selection described in
Section~\ref{sec:circuit-configuration}.

This comparison should be interpreted as an assessment of solution quality rather than evidence of quantum computational advantage. The objective was to determine whether the hybrid QAOA framework could recover feasible and compact solutions whose cardinalities matched those obtained using the classical reference method. Accordingly, the primary comparison metric was the number of selected variables in the final solution.

Table~\ref{tab:comparison-optimi} compares the solution cardinalities obtained using Optimi and the hybrid QAOA framework. The relative gap was calculated according to the definition provided in Section 4.7, using the Optimi cardinality as the reference. A zero gap indicates that the final solution returned by the QAOA framework contained the same number of selected variables as the corresponding Optimi-certified optimum.

\begin{table}[!htbp]
\centering
\caption{Comparison between the hybrid QAOA framework and the Optimi classical reference.}\label{tab:comparison-optimi}
\fontsize{8}{10}\selectfont
\renewcommand{\arraystretch}{1.1}
\setlength{\tabcolsep}{3pt}
\begin{tabular*}{0.92\textwidth}{@{\extracolsep{\fill}}ccccccc@{}}
\toprule
\textbf{Instance} & $\mathbf{p}$ & \shortstack{\textbf{Optimi optimal}\\\textbf{cardinality}} & \shortstack{\textbf{QAOA}\\\textbf{cardinality}} & \textbf{Gap (\%)} & \textbf{Coverage} & \shortstack{\textbf{Repair}\\\textbf{applied}} \\
\midrule
4  & 1 & 2 & 2 & 0\% & 100\% & No \\
9  & 1 & 3 & 3 & 0\% & 100\% & No \\
12 & 1 & 4 & 4 & 0\% & 100\% & No \\
16 & 1 & 4 & 4 & 0\% & 100\% & No \\
18 & 2 & 5 & 5 & 0\% & 100\% & No \\
20 & 1 & 6 & 6 & 0\% & 100\% & No \\
24 & 2 & 7 & 7 & 0\% & 100\% & No \\
\bottomrule
\end{tabular*}
\end{table}

For all seven benchmark instances, Optimi reported that an optimal solution had been found. The hybrid QAOA framework returned solutions with the same cardinalities, complete coverage, and a relative gap of 0\%. Therefore, the QAOA-framework solutions are combinatorially optimal for the evaluated instances with respect to the original covering problem. This conclusion refers to feasibility and objective cardinality and should not be interpreted as certification that the variational state reached the ground state of the Hamiltonian.

For the 24-variable instance, the workflow recovered
a directly feasible solution with the Optimi-certified
optimal cardinality of seven.  However, because the final execution combined p = 2 with adjusted initialization, penalty weight, learning rate, iteration budget, and top-k budget, the recovery of the optimum cannot be attributed exclusively to the increase in circuit depth.

Agreement in cardinality does not necessarily imply that QAOA and Optimi selected the same variables. Coverage problems may admit multiple feasible solutions with the same objective value but different combinations of selected variables. Consequently, differences between the variable indices selected by the two methods do not indicate inferior performance, provided that the QAOA-framework solution remains feasible and has the same cardinality as the Optimi reference solution. Equivalence should therefore be interpreted in terms of feasibility and solution cardinality rather than exact agreement between the selected subsets.

The execution times must be interpreted with caution. Optimi employs a specialized classical optimization procedure, whereas the QAOA framework was evaluated through classical simulation of quantum circuits. The reported QAOA times encompass the hybrid workflow, including variational optimization, evaluation of the exact probability distribution, top-\(k\) candidate evaluation, feasibility verification, and final selection. Furthermore, the values originate from computational procedures that are not directly equivalent and may not have been measured under identical execution conditions. Therefore, the timing data do not support the calculation of computational speedup or claims of temporal superiority for either approach.

Nevertheless, the increase in QAOA simulation time reveals an important practical limitation. The execution time increased from a few seconds for the smaller instances to 166,217.23 s, approximately 46.17 h, for the 24 subarea instance. Thus, although the framework maintained optimal solution quality for the evaluated instances, the classical simulation cost increased substantially. This behavior reflects the scalability limitations associated with simulating increasingly large quantum circuits on classical hardware and should not be interpreted as the expected execution time on a quantum processor.

Overall, the hybrid QAOA framework exhibited consistent solution quality across the evaluated instances. In all seven cases, it returned feasible solutions with complete coverage and cardinalities equal to those of the corresponding Optimi reference solutions. These findings support the suitability of the proposed formulation for the investigated coverage problems while also highlighting the computational challenges associated with increasing the number of qubits, circuit depth, and classical simulation cost. Nevertheless, the results establish equivalence in solution quality only for the evaluated instances and do not constitute evidence of quantum computational advantage.

\subsection{Computational Effort and Scalability}\label{sec:scalability}

In addition to solution quality, the computational effort associated with executing the hybrid QAOA framework on a classical simulator was evaluated. This analysis is relevant because, although QAOA is formulated as a hybrid quantum--classical method, all experiments reported in this study were performed through classical simulation of quantum circuits. Under these conditions, increasing the number of qubits affects the computational resources required to represent and manipulate the quantum state and to obtain the output distribution over candidate bitstrings.

Table~\ref{tab:execution-time} reports the end-to-end execution time and optimization budget for the seven evaluated instances. The reported QAOA values encompass the complete framework workflow, including matrix loading, Hamiltonian construction, variational optimization, probability-distribution processing, top-k candidate selection, feasibility verification, post-processing, and output-file generation. All executions returned directly feasible solutions, as discussed in Section~\ref{sec:feasibility-repair}; therefore, the present analysis focuses specifically on their computational cost.

\begin{table}[!htbp]
\centering
\caption{End-to-end execution time of the classically simulated hybrid QAOA framework.}\label{tab:execution-time}
\fontsize{8}{10}\selectfont
\renewcommand{\arraystretch}{1.1}
\setlength{\tabcolsep}{3pt}
\begin{tabular*}{0.88\textwidth}{@{\extracolsep{\fill}}cccccc@{}}
\toprule
\textbf{Instance} & \shortstack{\textbf{Number}\\\textbf{of qubits}} & \shortstack{\textbf{QAOA}\\\textbf{depth}} & \textbf{Iterations} & \textbf{QAOA time (s)} & \textbf{Optimi time (s)} \\
\midrule
4  & 4  & 1 & 100 & 3.38       & 7.437 \\
9  & 9  & 1 & 100 & 10.73      & 7.578 \\
12 & 12 & 1 & 100 & 17.84      & 14.593 \\
16 & 16 & 1 & 100 & 136.33     & 13.719 \\
18 & 18 & 2 & 100 & 855.49     & 7.294 \\
20 & 20 & 1 & 100 & 2,356.12   & 14.047 \\
24 & 24 & 2 & 200 & 166,217.23 & 9.085 \\
\bottomrule
\end{tabular*}
\begin{tablenotes}
\item[] The reported execution times are descriptive and should not be interpreted as a direct speed comparison because Optimi and the classically simulated QAOA framework use fundamentally different computational procedures and were not evaluated as equivalent implementations.
\end{tablenotes}
\end{table}

A substantial increase in total QAOA simulation time was observed across the evaluated instances. The 4 subarea instance was completed in 3.38 s, whereas the 16 subarea instance required 136.33 s. For the larger instances, the 18 subarea execution with p = 2 required 855.49 s, and the 20 subarea execution with p = 1 required 2,356.12 s. The 24 subarea instance required 166,217.23 s, corresponding to approximately 46.17 h.

The 24 subarea runtime should be interpreted in conjunction with its distinct experimental configuration, which used 200 iterations and evaluated up to 500,000 probability-ranked candidates. Therefore, the observed times do not define an isolated empirical scaling law with respect to the number of qubits or circuit depth. They instead document the practical computational effort of the complete statevector-simulated hybrid workflow under the adopted instance-specific configurations.

\subsection{Limitations and Future Perspectives}\label{sec:limitations}

The results obtained in this study demonstrate that the hybrid QAOA framework successfully generated feasible solutions with cardinalities equal to those provided by the Optimi classical reference for all evaluated instances. Nevertheless, the findings should be interpreted within the scope of the adopted experimental design. The limitations discussed in this section do not undermine the effectiveness demonstrated by the framework; instead, they define the conditions under which the results were obtained and identify directions for extending its validation.

As described in Section~\ref{sec:classical-optimization}, all experiments were conducted through classical simulation of quantum circuits. This approach provided a controlled environment for validating the Hamiltonian formulation, the variational procedure, and the classical candidate-selection workflow. However, the computational requirements of statevector simulation increase substantially with the number of qubits. The largest evaluated instance contained 24 variables and required approximately 46.17 h of end-to-end execution time under an instance-specific configuration. Consequently, the present results characterize the framework within the investigated classical simulation regime and should not be interpreted as an assessment of its execution time or scalability on quantum hardware.

The experimental set comprised seven coverage instances, containing between 4 and 24 variables. This range enabled the analysis of solution feasibility, cardinality, circuit depth, probability concentration, and computational effort as the problem size increased. Furthermore, it demonstrated that the proposed framework remained capable of recovering reference-level solutions across all evaluated dimensions. Nevertheless, the use of a limited number of matrices, without multiple structurally distinct instances for each dimension, restricts the extent to which the observed behavior can be generalized solely as a function of problem size. Future investigations should therefore include larger benchmark sets with different matrix densities, degrees of overlap, redundancy levels, and variable-connectivity patterns.

The experiments were also performed using an ideal quantum-circuit simulation, without explicitly considering quantum noise, gate errors, decoherence, measurement errors, or hardware-connectivity constraints. These factors can alter the implemented probability distributions and degrade solution quality on noisy intermediate-scale quantum devices. Therefore, evaluation using noisy simulators and real quantum backends constitutes an important next step for assessing the practical robustness of the proposed formulation. Such analyses should also consider the circuit depth after transpilation, the number of two-qubit gates, qubit connectivity, measurement-error mitigation, and other hardware-dependent effects. Execution on quantum hardware should be regarded as a test of practical robustness rather than as a guarantee of improved computational performance.

The reported results indicate that the configuration required to recover the Optimi-certified optimal cardinality was instance dependent. The 18 and 24 variable solutions were obtained using p = 2, whereas the 20 variable instance attained the optimum using p = 1. However, the final 24 variable execution also employed adjusted initialization, coverage weight, learning rate, iteration budget, convergence settings, and top-k budget. Therefore, the influence of circuit depth was not isolated experimentally, and neither a causal nor a monotonic relationship between depth and performance can be established from the present results.

The dependence of the variational optimization on its
initial parameter values was not systematically assessed
through repeated runs. Consequently, variability in
solution quality and computational effort across
different initializations remains unquantified.
Candidate probabilities were evaluated directly from
statevectors. A hardware implementation would require
measurement-based candidate collection and probability
estimation under a finite shot budget. The effect of
these measurement requirements on candidate ranking
and final solution quality remains to be investigated.

The classical post-processing stage also deserves further investigation. Greedy repair was incorporated into the framework as a safeguard for cases in which the probability-ranked candidates do not provide complete coverage. However, none of the final solutions reported in this study required repair: all were obtained directly from feasible candidates identified through the top-\(k\) selection procedure. This result is favorable because the equality between the QAOA-framework and Optimi cardinalities cannot be attributed to variables added during repair. At the same time, because the repair mechanism was not activated for the reported solutions, its effect on feasibility, final cardinality, and computational cost could not be empirically quantified. Future benchmark sets should therefore include more challenging instances in which repair is effectively required, allowing solution cardinalities before and after repair to be compared.

The framework also depends on experimental choices such as the penalty coefficients, circuit depth, optimizer settings, iteration budget, parameter-initialization strategy, and top-k budget. In this study, the 4 to 20 variable instances used the baseline configuration, whereas the 24-variable instance used a configuration identified through preliminary testing. Future research may investigate adaptive or instance-specific parameter-selection strategies through controlled sensitivity and ablation analyses.

Moreover, the present evaluation focused on the performance of the complete hybrid workflow. An ablation analysis was not conducted to isolate the individual contributions of the Hamiltonian formulation, circuit depth, top-\(k\) selection, feasibility verification, and greedy-repair procedure. Such an analysis could clarify how each component affects solution quality and computational effort. It could also support the development of simplified or more efficient configurations for different classes of coverage and domination problems.

Despite these considerations, the results provide consistent evidence of the suitability of the proposed approach. The framework successfully integrated a coverage-based Hamiltonian formulation, QAOA variational optimization, probabilistic candidate extraction, and classical feasibility verification. Across all seven evaluated instances, this combination returned directly feasible solutions with complete coverage and cardinalities equal to the corresponding Optimi reference solutions. These findings validate the proposed formulation and hybrid workflow within the investigated experimental scope.

Future work should extend the analysis to larger and more structurally diverse instances of covering and domination problems. Further investigations may compare alternative ansätze, constraint-preserving mixers, penalty formulations, parameter-initialization strategies, classical optimizers, warm-start procedures, and adaptive QAOA variants. Comparisons with additional exact solvers and classical heuristics would also provide a broader characterization of solution quality under equivalent computational budgets.

A progressive experimental program may initially consider larger ideal simulations, followed by noisy simulations incorporating realistic hardware models and, subsequently, execution on quantum processors. Repeated independent runs, sensitivity analyses, ablation studies, and systematic evaluations of matrix structure would provide a more comprehensive understanding of robustness and scalability.

Overall, the present study provides a successful validation of the proposed Hamiltonian formulation and hybrid QAOA workflow for the investigated instances. Although the results do not establish a general scalability law or quantum computational advantage, the consistent recovery of directly feasible solutions with cardinalities equal to the Optimi classical references provides a strong foundation for extending the framework to broader benchmark sets, statistically replicated experiments, and noisy quantum-computing environments.

\section{Conclusions}\label{sec:conclusions}
This work implemented a hybrid QAOA workflow for covering
and domination problems expressed through binary coverage
matrices. The workflow integrates a quadratic coverage
surrogate, trainable product-state preparation, affine
layer-angle parameterization, a composite $R_X$--$R_Y$
mixer, and classical candidate evaluation using the
original covering constraints and cardinality objective.

For the seven investigated instances, containing
4--24 decision variables, the retained solutions achieved
complete coverage and matched the Optimi-certified
optimal cardinalities, yielding a relative gap of
0\% in every case. No retained solution required
greedy repair. These results characterize the complete
workflow under the reported instance-specific
configurations. The Optimi reference cardinalities
informed empirical circuit-depth selection. In addition,
the candidate-selection rule examined every possible
bitstring for the 4- and 9-variable instances.

The study distinguishes the variational energy objective
from the feasibility and cardinality of the returned
solution. The quadratic coverage surrogate guides
optimization, while explicit classical verification
establishes satisfaction of the original constraints.
The experiments used exact statevector probabilities
and circuit depths of $p=1$ or $p=2$. They therefore
do not demonstrate parameter-count reduction at larger
depths or isolate the performance contribution of
individual circuit components.

The largest simulation required approximately 46.17 h
under its reported configuration. This runtime documents
the computational effort of the classical simulation
and does not establish performance on quantum hardware
or quantum computational advantage.

For gas-detector placement, each row of the coverage matrix could
represent a release scenario and each column a candidate detector
location. An entry would equal one if the predicted concentration
at that location reaches the detection threshold within a prescribed
time. The selected layouts could then be evaluated on additional
release scenarios by recording which releases are detected and the
time to first detection. Further work should
also examine structurally diverse instances, dependence
on initialization, controlled component comparisons,
and candidate extraction under finite-shot measurements.

\section*{Acknowledgments}

F. S. Luiz and A. K. F. Iwakami acknowledge support from the
São Paulo Research Foundation (FAPESP) under grants
2026/04387-7 and 2023/13524-0, respectively.
M. C. de Oliveira acknowledges support from FAPESP through the
Center for Research and Innovation on Smart and Quantum Materials
(CRISQuaM, grant 2024/00998-6) and from the Brazilian National
Council for Scientific and Technological Development (CNPq)
through the National Institute of Science and Technology for
Applied Quantum Computing (INCT-CQA, grant 408884/2024-0).
S. S. V. Vianna acknowledges financial support from the
Brazilian National Council for Scientific and Technological
Development (CNPq) under grant 302766/2026-0.

\section*{Data Availability Statement}
The numerical results supporting the findings of this study are reported in the tables and figures of this article. Enquiries regarding the underlying benchmark matrices and implementation scripts may be addressed to the corresponding author.

\section*{Conflict of Interest}

Authors have no conflict of interest relevant to this article.

\clearpage

\end{document}